\documentclass[
    aps,
    pre,
    reprint,
    floatfix,
    superscriptaddress,
    amsmath,
    amssymb
]{revtex4-2}

\usepackage{amsmath,amssymb,amsthm,mathtools}
\usepackage{bm}
\usepackage{physics}

\usepackage{graphicx}
\usepackage{booktabs}
\usepackage{multirow}
\usepackage{longtable}

\usepackage{enumitem}
\usepackage{xcolor}

\usepackage{xurl}
\usepackage{hyperref}
\usepackage{orcidlink}
\hypersetup{
    colorlinks=true,
    linkcolor=blue,
    citecolor=blue,
    urlcolor=blue
}

\usepackage[T1]{fontenc}
\usepackage{lmodern}
\usepackage{microtype}
\usepackage{textcase}

\newcommand{\Msonic}{\mathcal{M}}
\newcommand{\MA}{\mathcal{M}_{A0}}

\newcommand{\PDFs}{\NoCaseChange{PDFs}}
\newcommand{\avg}[1]{\left\langle #1 \right\rangle}

\begin{document}

\title{The distribution of mass-density-gradients in compressible magnetohydrodynamic turbulence: implications for refraction in laboratory and astrophysical plasmas}

\author{Daniel Hagyard\,\orcidlink{0009-0006-7019-6274}}
\email{daniel.hagyard@mail.utoronto.ca}
\affiliation{Department of Physics, University of Toronto, Toronto, ON M5S 1A7, Canada}

\author{James R. Beattie\,\orcidlink{0000-0001-9199-7771}}
\email{beattie@ias.edu}
\thanks{NASA Hubble Fellow}
\affiliation{School of Natural Sciences, Institute for Advanced Study, Princeton, NJ 08540, USA}
\affiliation{Department of Astrophysical Sciences, Princeton University, Princeton, NJ 08540, USA}
\affiliation{Canadian Institute for Theoretical Astrophysics, Toronto, ON M5S 3H8, Canada}

\author{Stefano Merlini\,\orcidlink{0000-0002-7128-8895}}
\affiliation{Blackett Laboratory, Imperial College London, London, SW7 2BW, UK}

\author{Vicente Valenzuela-Villaseca\,\orcidlink{0000-0001-6772-1441}}
\affiliation{Lawrence Livermore National Laboratory, Livermore, CA 94550, USA}
\affiliation{Plasma Science and Fusion Center, Massachusetts Institute of Technology, Cambridge, MA 02139, USA}

\author{Bart Ripperda\,\orcidlink{0000-0002-7301-3908}}
\affiliation{Canadian Institute for Theoretical Astrophysics, Toronto, ON M5S 3H8, Canada}
\affiliation{Department of Physics, University of Toronto, Toronto, ON M5S 1A7, Canada}
\affiliation{D. A. Dunlap Department of Astronomy, University of Toronto, Toronto, ON M5S 3H4, Canada}
\affiliation{Perimeter Institute for Theoretical Physics, Waterloo, ON N2L 2Y5, Canada}

\begin{abstract}
     Electron-density gradients produce refractive-index gradients in laboratory and astrophysical plasmas and thereby influence light propagation and potentially producing extreme scattering events---large, frequency-dependent changes in the observed flux of compact radio sources. We derive a three-parameter analytical model for the one-point probability density functions (PDFs) of mass-density gradients in isothermal magnetohydrodynamic turbulence. Writing the mass density as $\rho$, spatially varying compression and stretching in the exact evolution equation for $\grad\log\rho$ motivate a Fokker--Planck model with linear drift and quadratic diffusion terms. We transform its stationary conditional PDF and integrate over a Gaussian log-density distribution to obtain PDFs and moments of $\grad\rho$. We test and calibrate the model using 32 driven, statistically stationary turbulence simulations spanning sonic Mach numbers $0.5\leq\Msonic\leq10$ and mean-field Alfv\'enic Mach numbers $0.1\leq\MA\leq10$, covering compressibility and magnetization regimes relevant to the warm ionized and cold molecular interstellar medium. Our fits reproduce the gradient-component PDFs, and an isotropic joint model predicts the gradient-magnitude PDFs without fitting them independently. The measured variance of the gradient-magnitude increases by approximately four orders of magnitude between $\Msonic=0.5$ and $10$. The modeled variance follows this trend but overestimates the strongly supersonic values by approximately a factor of a few. Magnetic fields and currents preferentially lie tangent to density isosurfaces, consistent with the geometry required for force balance, and supporting the connection between current sheets and $\grad\rho$ structures. Under some simplifying assumptions, we estimate model exceedance probabilities for transverse electron-column gradients of $10^1$--$10^5\,\mathrm{cm}^{-3}$, giving simple probabilities for the large $\grad\rho$ required for extreme scattering events.
\end{abstract}

\maketitle

\section{Introduction}\label{sec:intro}
    Highly-compressible turbulence in astrophysical plasmas and laboratory experiments produces substantial fluctuations in plasma density. In astrophysical plasmas, these plasma density fluctuations play a number of diverse and important roles. In the cold phase interstellar medium, these fluctuations seed the initial conditions for star formation \citep[e.g.,][]{MacLowKlessen2004,KrumholzMcKee2005,FederrathKlessen2012,Burkhart2018_density_pdf,MoczBurkhart2019}. In the circumgalactic medium, the turbulence is observed through emission related to over-dense regions in the plasma, and hence even small density fluctuations are utilized to measure the plasma properties \citep[e.g.,][]{Chen2024_CGM_turbulence,Ocker2025_cgm_turbulence,Chen2026_3d_geometry}. Density structures also affect the propagation of electromagnetic waves: spatial variations in electron density change the refractive index, producing scattering and scintillation \citep[e.g.,][]{Narayan1992_scintillation}. Hence, the density and its gradient statistics are of broad interest in astrophysics, which we discuss further below.
    
    In isothermal turbulence, the log-density $s=\ln(\rho/\rho_0)$, where $\rho_0$ is the mean mass density, has been studied extensively and is found to be approximately Gaussian \citep{VazquezSemadeni1994,PadoanEtAl1997,PassotVazquezSemadeni1998}. This expectation follows from an idealized picture in which successive, statistically independent compressions and rarefactions multiply the density, making their contributions additive in $s$; the central limit theorem then motivates a Gaussian PDF for $s$, corresponding to a lognormal PDF for $\rho$ \citep{VazquezSemadeni1994,PassotVazquezSemadeni1998}. The variance of \(s\), $\sigma_s^2$, which is the single statistic parameterizing the lognormal model, depends on the turbulent sonic Mach number, $\Msonic$, the mixture of solenoidal and compressive driving, and plasma beta $\beta$ \citep{FederrathEtAl2008,FederrathEtAl2010,PadoanNordlund2011,Molina2012,FederrathKlessen2012,Beattie2021,Sharda2022_driving_parameter}. However, intermittency (in $s$), mass conservation considerations, and the timescale difference between voids and shocks produce departures from perfect lognormality \citep{Hopkins2013,SquireHopkins2017,RobertsonGoldreich2018,Beattie2022Intermittency,Scannapieco2024}. Further developments in modeling the statistics of $s$ (and $\mathrm{d}s/\mathrm{d}t$) have been made through stochastic and Lagrangian models that relate the $s$ PDF to shocks, expansions, and finite correlation times \citep{ScannapiecoSafarzadeh2018,MoczBurkhart2019,RabatinCollins2023,Scannapieco2024,Grete2025_correlation_time_density_PDF,BeattieEtAl2026Strouhal,Scannapieco2026_density_correlation_time,DesireEtAl2026Driving}, which include some of the intermittency effects. In this study, we utilize the underlying lognormal theory to help us derive the full $\grad\rho$ distribution model via the chain rule. This misses some of the higher-order asymmetries in the $s$ distribution, but we show that these do not matter too much for our analysis.
        
    One of the key reasons why we extend our analysis from $s$ to $\grad\rho$ is to characterize the statistics for electromagnetic waves interacting with the plasma via the refractive index. In the cold-plasma approximation, at wave frequencies well above the plasma, electron-cyclotron, and collision frequencies, the scalar refractive index satisfies
    \begin{equation}
        n_{\mathrm{ref},\lambda}
        =\left(1-\frac{n_e}{n_{\mathrm{cr},\lambda}}\right)^{1/2}
        \simeq1-\frac{n_e}{2n_{\mathrm{cr},\lambda}},
        \label{eq:intro_refractive_index}
    \end{equation}
    where $\lambda$ is the vacuum wavelength, $n_{\mathrm{cr},\lambda}=\pi/(r_e\lambda^2)$ is the critical density, and $r_e$ is the classical electron radius \citep{Chen2016a}. Thus $\grad n_{\mathrm{ref},\lambda}\simeq-\grad n_e/(2n_{\mathrm{cr},\lambda})$. In the straight-ray, small-angle limit of geometric optics, the electron column density, $N_e$, determines the phase shift relative to vacuum, $\Phi$, while its transverse gradient determines the ray deflection, $\bm{\alpha}$:
    \begin{align}
        N_e&\equiv\int n_e\,\mathrm{d}\ell,
        \qquad\Phi\simeq-r_e\lambda N_e,
        \label{eq:intro_radio_phase}\\
        \bm{\alpha}&\simeq-\frac{r_e\lambda^2}{2\pi}\grad_\perp N_e.
        \label{eq:intro_radio_deflection}
    \end{align}
    Here $\grad_\perp$ denotes the gradient in the plane perpendicular to the line of sight. These relations underlie both laboratory optical diagnostics and models of interstellar plasma lensing \citep{Hutchinson2002, HareEtAl2021Refractometer, MerliniEtAl2023RadiativeShocks, CleggEtAl1998, TuntsovEtAl2016, RogersEtAl2020Filaments}. The refractive index, $n_{\mathrm{ref},\lambda}$, determines the phase accumulated along the light path, while its transverse gradients deflect the rays, allowing optical diagnostics to probe the underlying electron-density structure. These measurements integrate the interaction between the plasma and electromagnetic (EM) wave along the line of sight: the phase shift depends on the electron column density, while the angular deflection depends on its transverse gradient. Predicting these phase shifts and angular deflections therefore requires both local gradient statistics and their spatial organization along the line of sight. By modeling the full $\grad\rho$ probability distribution functions in component and magnitude, this is the key deliverable from our study.
    
    In laboratory astrophysics experiments laser probes are able to measure density structure in turbulent and laminar plasma flows. For example, imaging refractometry measures angular deflections along one axis while retaining spatial resolution along the other \citep{HareEtAl2021Refractometer,MerliniEtAl2023RadiativeShocks}. In the geometric-optics limit, the angular deflections measured by imaging refractometry probe the corresponding components of $\grad_\perp N_e$ through \autoref{eq:intro_radio_deflection}. Shadowgraphy techniques instead measure intensity variations produced by the redistribution of rays. For a thin screen in the geometric-optics limit, negligible absorption, weak intensity modulations, and uniform incident illumination give a contrast proportional to the transverse Laplacian of the electron column density, $\nabla_\perp^2N_e$ \citep{GopalEtAl2007Shadowgraphy,KasimEtAl2017Shadowgraphy}. Inferring turbulent plasma properties from these measurements requires a statistical connection not only between the probe and the underlying density structure, but also the turbulence itself, which is rarely traced by the density and its gradients \citep{Federrath2009}. Our models of the refracting gradients statistics provide part of this connection and complement numerical studies of shock-driven laboratory turbulence \citep{MerliniEtAl2026LabTurbulence}. Beyond the laboratory, many observations of the interstellar medium (ISM) are constrained mostly to the statistics of the density (or proxies of the density, e.g., dust continuum emission). We outline in the next paragraphs some of the observations that are directly impacted by understanding in more detail the $\grad\rho$ statistics.
    
    In the ISM, interference among scattered waves produces diffractive scintillation, while focusing and defocusing by larger-scale plasma structure produce refractive scintillation. Both depend on observing frequency and on the relative motion of the source, plasma, and observer \citep{Rickett1990,CordesEtAl2006Arcs}. Using the scintillation measurements one can constrain an electron-density spectrum close to the Kolmogorov $k^{-5/3}$ expectation \citep{Kolmogorov1941} over $\sim10^6$--$10^{13}\,\mathrm{m}$ \citep{Rickett1990,ArmstrongEtAl1995}, and H$\alpha$ measurements are consistent with its continuation to $\sim10^{17}\,\mathrm{m}$ \citep{ChepurnovLazarian2010}. In this picture, there is a volume-filling turbulent plasma that the light passes through, with strong fluctuations in density and density gradients that passively trace the turbulence that the scintillation signal traces.
    
    Another interpretation of how the underlying medium interacts with light is through discrete refracted images that can interfere coherently \citep{JowEtAl2023Regimes}, producing the same scintillation signatures. These are motivated by large, frequency-dependent flux changes in compact radio sources that indicate localized plasma lenses with transverse scales of order an AU \citep{CleggEtAl1998,Coles2015_ESE,TuntsovEtAl2016}. Independent VLBI measurements of pulsar B0834+06 reveal strongly anisotropic scattering with localized substructure \citep{BriskenEtAl2010Scattering}. Such observations motivate sheet-like lens geometries, including convergent lenses produced by underdense sheets \citep{PenKing2012Convergent} and corrugated-sheet models \citep{PenLevin2014,JowEtAl2024Cusps}. In the latter model, \citet{JowEtAl2024Cusps} model extreme scattering events (ESEs) using cusp-shaped projected density profiles, extending the fold-lens description of pulsar scintillation developed by \citet{PenLevin2014}. The inferred transverse electron-column gradients depend on lens geometry and density contrast. For example, \citet{TuntsovEtAl2016} infer mean gradients of $330$ and $380\,\mathrm{cm}^{-3}$ for their anisotropic and axisymmetric models, respectively, assuming an effective transverse speed of $50\,\mathrm{km\,s}^{-1}$ and lens distance of $1\,\mathrm{kpc}$. These values provide an observational reference below the $10^3$--$10^5\,\mathrm{cm}^{-3}$ thresholds considered below, motivating our inclusion of smaller thresholds in \autoref{sec:ism_thresholds}. \citet{Kempski2024ESE} summarize ESE constraints spanning $10^3$--$10^5\,\mathrm{cm}^{-3}$ and further unify the ESE with potential candidates for cosmic ray diffusion. In these models, the ESE is a current sheet, which scatters cosmic rays (CRs) through the intense curvature, and interacts with the light through the large electron number-density gradients associated with the sheet \citep{GoldreichSridhar2006FoldedFields,PenLevin2014,Kempski2024ESE}. These inferred column gradients motivate our calculation of gradient exceedance probabilities: given an assumed ionization fraction and coherent path length, how frequently does the modeled density-gradient distribution exceed the thresholds suggested by plasma-lensing observables?
    
    In the simplest case, the electron number-density gradients (and hence $\nabla\rho$) can be associated with current sheets in approximate equilibrium, similar to a Harris current sheet, which is an exact MHD equilibrium solution. For spatially uniform ionization fraction and composition, these gradients are proportional to the mass-density gradient, $\nabla\rho$. With the convention $\bm{J}\equiv\grad\times\bm{B}$ used here, isothermal force balance requires $\bm{J}\times\bm{B}/(4\pi)\simeq\grad P=c_s^2\grad\rho$, which implies both $\bm{B}$ and $\bm{J}$ must lie tangent to density isosurfaces, $\cos\bm{B}\cdot\grad\rho/(|\bm{B}||\grad\rho|) = \cos\bm{J}\cdot\grad\rho/(|\bm{J}||\grad\rho|) = 0$. Here $P$ is the thermal pressure and $c_s$ is the isothermal sound speed, so that $P=c_s^2\rho$. The orientations of the gradients can therefore test a geometrical requirement for this interpretation. Related diagnostics use polarization maps \citep{BurkhartEtAl2014} and density-gradient--magnetic-field orientations \citep{SolerEtAl2013HRO,SolerHennebelle2017} to probe magnetic geometry. We examine these orientations in our study to understand the organization of $\grad\rho$ across a broad range of plasma properties.
    
    This study is organized as follows. In \autoref{sec:theory}, we derive the density-gradient PDF and moment model. In \autoref{sec:methods}, we describe the numerical simulations and fitting procedures. In \autoref{sec:results}, we examine gradient morphology and orientation, compare the component and magnitude PDFs with the model, and assess the predicted magnitude variance. In \autoref{sec:applications}, we apply the component PDFs to interstellar column-gradient thresholds under prescribed coherence and to laboratory refractometry, and discuss the additional spatial information required for shadowgraphy. We summarize our results in \autoref{sec:conclusion}. 
\section{A Fokker--Planck model for density-gradient \PDFs}\label{sec:theory}
    The goal of this section is to model $p(\partial_i s\mid s)$, transform to mass-density gradients, $p(\partial_i \rho\mid s)$, and integrate (marginalize) over the $s$ distribution, $p(\partial_i \rho) = \int ds\, p(\partial_i \rho\mid s)$ to model $p(\partial_i \rho)$. As introduced earlier, but repeated for clarity, the log-density is
    \begin{equation}
        s \equiv \ln\!\left(\frac{\rho}{\rho_0}\right),
        \qquad
        \rho = \rho_0 e^s ,
    \end{equation}
    where $\rho_0$ is the constant mean density in the periodic domain. Then
    \begin{equation}
        \partial_i\rho = \rho_0 e^s\partial_i s,
        \qquad
        |\grad\rho| = \rho_0 e^s|\grad s|.
        \label{eq:fp_density_gradient_mapping}
    \end{equation}
    Here $i$ labels a Cartesian component, and all PDFs use volume weighting. We leave the log-density PDF $p_s(s)$ unspecified in the derivation. For simulation comparisons, we adopt a Gaussian with variance $\sigma_s^2$ and mean $-\sigma_s^2/2$, ensuring $\avg{e^s}=1$, but of course it may indeed vary from the simple Gaussian distribution function \citep{Hopkins2013,MoczBurkhart2019,Beattie2022Intermittency}.

\subsection{Gradient evolution and effective stochastic model}\label{sec:gradient_evolution_model}
    For velocity $\bm u$, the divergence is $\theta\equiv\grad\cdot\bm u$ and the material derivative is $D_t \equiv \partial_t+\bm{u}\cdot\grad$. Mass conservation gives
    \begin{equation}
        D_t s = -\theta,
    \end{equation}
    Commuting $D_t$ with a spatial derivative, as in \citet{SolerHennebelle2017}, gives
    \begin{equation}
        D_t(\partial_i s)
        =
        -\partial_i\theta
        -
        (\partial_i u_j)(\partial_j s)
        \equiv R_i,
        \label{eq:fp_grad_s_evolution}
    \end{equation}
    where we sum over the repeated index $j$. The terms $-\partial_i\theta-\sum_{j\ne i}(\partial_i u_j)(\partial_j s)$ can generate $\partial_i s$ from zero through spatially varying compression or coupling to other components. The diagonal term $-(\partial_i u_i)(\partial_i s)$ amplifies an existing component for $\partial_i u_i<0$ and reduces it for $\partial_i u_i>0$. If $\partial_i s$ varies slowly over the deformation-rate correlation time (slowly compared to the viscous scale gradients, as in the nonlinear dynamo; \citealt{Kriel2026_nonlinear_dynamo}), this term contributes increment variance proportional to $(\partial_i s)^2$. The other terms can supply variance at $\partial_i s=0$ and cross-correlations (discussed further in \autoref{app:fp_increments}).

    We consider trajectory increments over intervals longer than the residual correlation time but shorter than the evolution times of $s$ and $\partial_i s$ \citep{CallahamEtAl2021Langevin}. At fixed $s$, we assume invariance under simultaneous reversal of $\partial_i s$ and its increment. This symmetry makes the conditional mean odd and the variance even in $\partial_i s$ (discussed in detail in \autoref{app:fp_increments}). The overall effect of this is that the random walk in $\partial_i s$ retains a linear conditional mean and constant-plus-quadratic variance, neglecting higher powers. We additionally assume positive mean relaxation, which the instantaneous deformation term does not guarantee. Matching moments conditioned on the initial gradient and density to an It\^o diffusion gives 
    \begingroup

    \begin{equation}
    \begin{aligned}[b]
        \mathrm{d}(\partial_i s)
        &=
        -\gamma_i(s)(\partial_i s)\,\mathrm{d}t
        \\
        &\quad+
        \sqrt{2\kappa_{0,i}(s)+2\kappa_{1,i}(s)(\partial_i s)^2}\,
        \mathrm{d}W_i ,
    \end{aligned}
    \label{eq:fp_component_sde}
    \end{equation}
    \endgroup
    where $W_i$ is a standard Wiener process and we do not sum over $i$ \citep{FormanSorensen2008,Monthus2023Pearson}.

    The rate $\gamma_i>0$ describes mean relaxation after averaging over rapid fluctuations and need not equal $\avg{\partial_i u_i\mid s}$. The coefficients $\kappa_{0,i}>0$ and $\kappa_{1,i}\geq0$ set the diffusion at zero amplitude and its quadratic increase. Their dimensions are $[\gamma_i]=[\kappa_{1,i}]=T^{-1}$ and $[\kappa_{0,i}]=L^{-2}T^{-1}$. These coefficients combine unresolved compression and deformation without uniquely separating them.

    We model $p(\partial_i s\mid s)$ with the stationary law of this fixed-$s$ process. We test the stationary PDFs, while their dynamical interpretation requires the additional coarse-graining conditions which we go through in some detail in \autoref{app:fp_coarse_graining}. Overall, the terms we get from coarse-graining are not incredibly interpretable, and we find that they are numerically noisy to compute, so we instead have to collapse our terms into fit parameters that we fit to our simulations later in the study.

\subsection{Stationary component PDF}\label{sec:stationary_component_pdf}

    Holding $s$ fixed, we obtain the Fokker--Planck equation from the It\^o process in \autoref{eq:fp_component_sde},
    \begin{widetext}
    \begin{equation}
        \partial_t p(\partial_i s\mid s)
        =
        \frac{\partial}{\partial(\partial_i s)}
        \left[
            \gamma_i(s)(\partial_i s)p(\partial_i s\mid s)
        \right]
        +
        \frac{\partial^2}{\partial(\partial_i s)^2}
        \left[
            \left(\kappa_{0,i}(s)+\kappa_{1,i}(s)(\partial_i s)^2\right)
            p(\partial_i s\mid s)
        \right].
        \label{eq:fp_component_fpe}
    \end{equation}
    For a stationary solution with $\partial_t p=0$, we impose vanishing probability flux as $\partial_i s\rightarrow\pm\infty$. One integration over $\partial_i s$ then gives
    \begin{equation}
        -\gamma_i(s)(\partial_i s)p
        -
        \frac{\partial}{\partial(\partial_i s)}
        \left[
            \left(\kappa_{0,i}(s)+\kappa_{1,i}(s)(\partial_i s)^2\right)p
        \right]
        =0,
        \label{eq:fp_zero_current}
    \end{equation}
    where $p=p(\partial_i s\mid s)$. Expanding the derivative and dividing by $p$ gives
    \begin{equation}
        \left(\kappa_{0,i}+\kappa_{1,i}(\partial_i s)^2\right)
        \frac{\partial\ln p}{\partial(\partial_i s)}
        =
        -\left(\gamma_i+2\kappa_{1,i}\right)(\partial_i s),
    \end{equation}
    where we suppress the $s$-dependence of the coefficients for readability. Integrating gives
    \begin{equation}
        p(\partial_i s\mid s)
        \propto
        \left[
            \kappa_{0,i}(s)+\kappa_{1,i}(s)(\partial_i s)^2
        \right]^{-m_i(s)} .
    \end{equation}
    Normalization fixes the prefactor,
    \begin{equation}
        p(\partial_i s\mid s)
        =
        \frac{\Gamma[m_i(s)]}
        {\sqrt{\pi}\,a_i(s)\Gamma[m_i(s)-1/2]}
        \left[
            1+\frac{(\partial_i s)^2}{a_i^2(s)}
        \right]^{-m_i(s)},
        \label{eq:fp_pearson_partial_i_s}
    \end{equation}
    for $\kappa_{1,i}>0$, with
    \begin{equation}
        a_i^2(s)=\frac{\kappa_{0,i}(s)}{\kappa_{1,i}(s)},
        \qquad
        m_i(s)=1+\frac{\gamma_i(s)}{2\kappa_{1,i}(s)} .
        \label{eq:fp_pearson_params}
    \end{equation}
    The scale $a_i$ has dimensions $L^{-1}$ and is not the standard deviation of $\partial_i s$. At $|\partial_i s|=a_i$, the additive and multiplicative diffusion terms (via stretching and compression) are equal, $\kappa_{0,i}=\kappa_{1,i}(\partial_i s)^2$. The exponent $m_i$ controls the tail, while the variance depends on both parameters, $a_i^2/(2m_i-3)=\kappa_{0,i}/(\gamma_i-\kappa_{1,i})$ for $m_i>3/2$. This symmetric Pearson type-VII density normalizes for $m_i>1/2$ and is a Student-$t$ distribution with $2m_i-1$ degrees of freedom and scale $a_i/\sqrt{2m_i-1}$ \citep{Monthus2023Pearson}. As $\kappa_{1,i}\rightarrow0$ at fixed positive $\kappa_{0,i}$ and $\gamma_i$, the PDF approaches a Gaussian with variance $\kappa_{0,i}/\gamma_i$.

    At fixed $s$, \autoref{eq:fp_density_gradient_mapping} rescales the component by $\rho_0e^s$,
    \begin{equation}
        p(\partial_i\rho\mid s)
        =
        \frac{1}{\rho_0e^s}
        p_{\partial_i s}
        \left(
            \frac{\partial_i\rho}{\rho_0e^s}\middle|s
        \right),
    \end{equation}
    so
    \begin{equation}
        p(\partial_i\rho\mid s)
        =
        \frac{\Gamma[m_i(s)]}
        {\sqrt{\pi}\,\rho_0e^s a_i(s)\Gamma[m_i(s)-1/2]}
        \left[
            1+
            \frac{(\partial_i\rho)^2}
            {\rho_0^2e^{2s}a_i^2(s)}
        \right]^{-m_i(s)} .
        \label{eq:fp_pearson_rhoi_conditional}
    \end{equation}
    \end{widetext}
    Integrating over density gives the marginal component PDF,
    \begin{equation}
        p(\partial_i\rho)
        =
        \int_{-\infty}^{\infty}
        p(\partial_i\rho\mid s)p_s(s)\,\mathrm{d}s .
        \label{eq:fp_pearson_rhoi_marginal}
    \end{equation}
    Gradient-PDF fits infer an effective Gaussian width $\sigma_s$, not an independent density variance. It sets the spread of density multipliers $e^s=\rho/\rho_0$ and can compensate for departures from Gaussian density or constant Pearson parameters. For $a_i$ and $m_i$ independent of $s$, increasing $a_i$ at fixed $(m_i,\sigma_s)$ stretches the PDF toward larger absolute gradients. Decreasing $m_i$ at fixed $(a_i,\sigma_s)$ makes the conditional tail shallower, $p(\partial_i s\mid s)\propto|\partial_i s|^{-2m_i}$. All three parameters therefore enter the $\partial_i\rho$ variance,
    \begin{equation}
        \mathrm{Var}(\partial_i\rho)
        =\frac{\rho_0^2a_i^2 e^{\sigma_s^2}}{2m_i-3},
        \qquad m_i>\frac{3}{2}.
        \label{eq:fp_component_variance_interpretation}
    \end{equation}
    Hence, an increase in gradient variance need not reflect a change in any single parameter alone.

    Stationary fits determine the rate ratios $a_i^2=\kappa_{0,i}/\kappa_{1,i}$ and $m_i-1=\gamma_i/(2\kappa_{1,i})$, not the individual rates. Conditional mean trajectory increments and their residual variance can estimate $\gamma_i$ and $(\kappa_{0,i},\kappa_{1,i})$, respectively, using the estimators in \autoref{app:fp_coarse_graining} (\autoref{eq:fp_gamma_budget} and \autoref{eq:fp_kappa_budget}). \autoref{eq:fp_pearson_params} then gives $a_i(s)$ and $m_i(s)$ without a stationary-PDF model. The rate-ratio relations are exact for the assumed model, but the increment estimates require the Appendix's coarse-graining and finite-lag tests. Neither the rate ratios nor these estimates separate compression from strain or determine $p_s$ and its Gaussian width $\sigma_s$.

\begin{figure*}[!htbp]
    \centering
    \includegraphics[width=\linewidth]{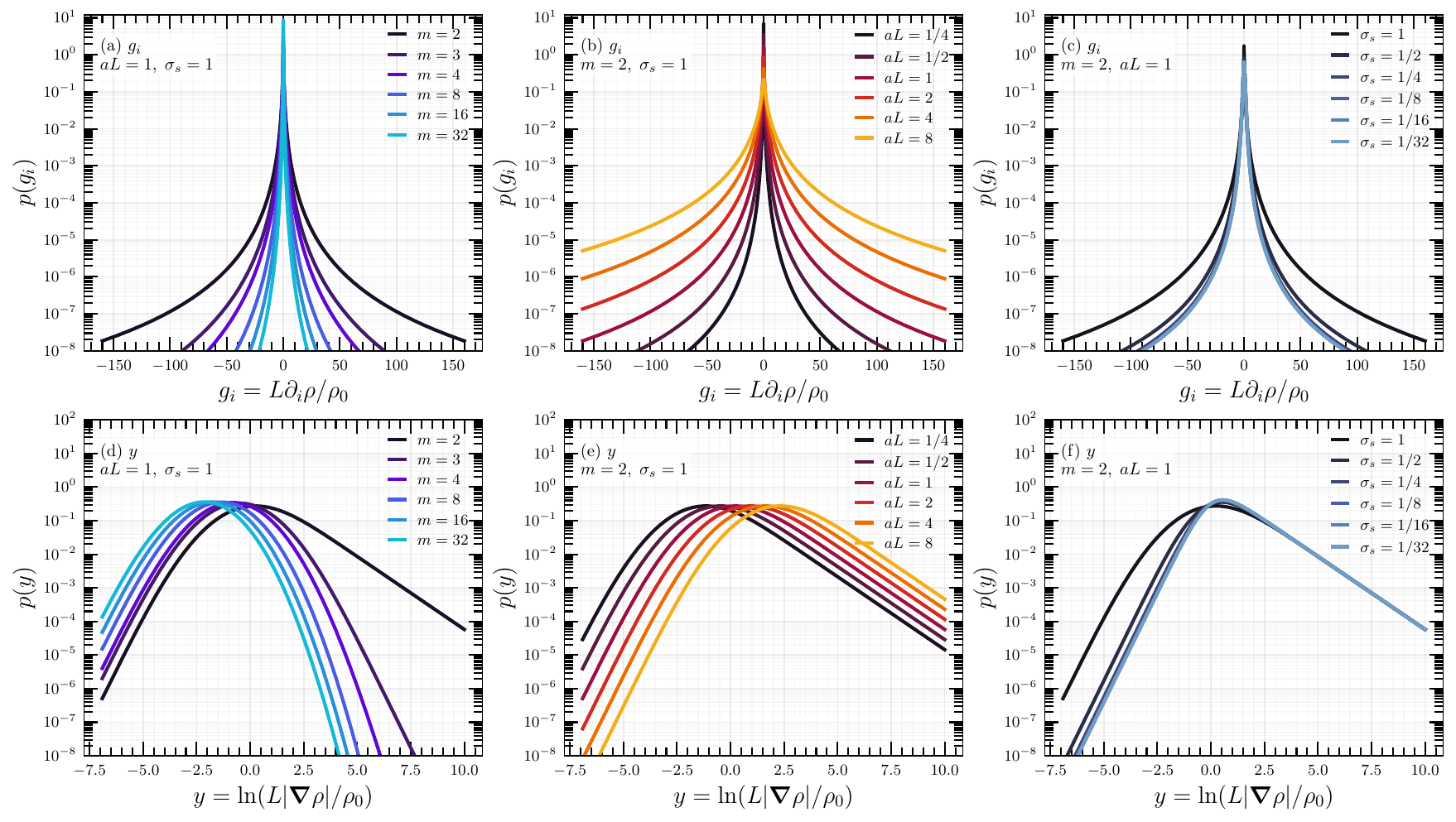}
    \caption{We plot the Fokker--Planck density-gradient PDFs in box units. Top-row curves show the PDF of the dimensionless signed component $g_i\equiv L\partial_i\rho/\rho_0$. Bottom-row curves show the PDF of $y\equiv\ln(L|\grad\rho|/\rho_0)$. From left to right, the columns vary the exponent $m$, scale $aL$, and log-density width $\sigma_s$. We provide a written summary of the meaning for each parameter in \autoref{tab:pdf_parameter_roles}. We sample $m=(2,3,4,8,16,32)$, $aL=(1/4,1/2,1,2,4,8)$, and $\sigma_s=(1,1/2,1/4,1/8,1/16,1/32)$. Panel annotations list the two fixed parameters. The exponent $m$ denotes the component law in the top row and the vector law in the bottom row. The radial examples with $m=2$ normalize but have divergent mean and variance. We set $L=\rho_0=1$ and take $p_s$ to be Gaussian with mean $-\sigma_s^2/2$, so $\avg{\rho/\rho_0}=1$.}
    \label{fig:fp_density_gradient_parameter_sweep}
\end{figure*}

\begin{widetext}
\subsection{Magnitude PDF}\label{sec:magnitude_pdf_model}

    A magnitude PDF requires a joint-distribution model beyond the component marginals. We adopt the isotropic fixed-$s$ It\^o vector process
    \begin{equation}
        \mathrm{d}(\partial_i s)
        =
        -\gamma(s)(\partial_i s)\,\mathrm{d}t
        +
        \sqrt{
            2\kappa_0(s)+2\kappa_1(s)|\grad s|^2
        }\,\mathrm{d}W_i ,
        \label{eq:fp_isotropic_vector_sde}
    \end{equation}
    with independent standard Wiener processes $W_i$ and $\kappa_0,\kappa_1>0$. Although the Wiener processes are independent, the shared $|\grad s|$-dependent diffusion makes the gradient components statistically dependent. These vector-model coefficients need not equal those of the component models.

    Zero stationary probability current, i.e., $\partial_t p = 0$, in each component gives
    \begin{equation}
        p(\grad s\mid s)
        =
        \frac{\Gamma[m(s)]}
        {\pi^{3/2}a^3(s)\Gamma[m(s)-3/2]}
        \left[
            1+\frac{|\grad s|^2}{a^2(s)}
        \right]^{-m(s)},
    \end{equation}
    where
    \begin{equation}
        a^2(s)=\frac{\kappa_0(s)}{\kappa_1(s)},
        \qquad
        m(s)=1+\frac{\gamma(s)}{2\kappa_1(s)} .
        \label{eq:fp_pearson_magnitude_params}
    \end{equation}
    The vector PDF normalizes for $m(s)>3/2$ and has a finite second moment for $m(s)>5/2$. Its one-dimensional marginal has scale $a_i=a$ and exponent $m_i=m-1$. Thus $m=m_i+1$ applies to a common isotropic parent, not arbitrary unequal directional fits. \autoref{sec:component_to_magnitude} describes the approximation used to combine such fits.

    Integrating over solid angle gives the radial density on $|\grad s|\geq0$,
    \begin{equation}
        p(|\grad s|\mid s)
        =
        \frac{4\Gamma[m(s)]}
        {\sqrt{\pi}\,a^3(s)\Gamma[m(s)-3/2]}
        |\grad s|^2
        \left[
            1+\frac{|\grad s|^2}{a^2(s)}
        \right]^{-m(s)} .
        \label{eq:fp_pearson_abs_grad_s_conditional}
    \end{equation}
    Using $|\grad\rho|=\rho_0e^s|\grad s|$ gives
    \begin{equation}
        p(|\grad\rho|\mid s)
        =
        \frac{4\Gamma[m(s)]}
        {\sqrt{\pi}\,(\rho_0e^s)^3a^3(s)\Gamma[m(s)-3/2]}
        |\grad\rho|^2
        \left[
            1+
            \frac{|\grad\rho|^2}
            {\rho_0^2e^{2s}a^2(s)}
        \right]^{-m(s)} ,
        \label{eq:fp_pearson_abs_grad_rho_conditional}
    \end{equation}
    and the marginalized magnitude PDF is
    \begin{equation}
        p(|\grad\rho|)
        =
        \int_{-\infty}^{\infty}
        p(|\grad\rho|\mid s)p_s(s)\,\mathrm{d}s .
        \label{eq:fp_pearson_abs_grad_rho_marginal}
    \end{equation}
    \end{widetext}
    Together, $p_s(s)$ and the Pearson parameters specify the component and magnitude PDFs in \autoref{eq:fp_pearson_rhoi_marginal} and \autoref{eq:fp_pearson_abs_grad_rho_marginal}. Varying $(a_i,m_i)$ with $s$ adds density dependence beyond the factor $e^s$, while variation with $i$ permits anisotropic component PDFs. In  \autoref{fig:fp_density_gradient_parameter_sweep} we vary $m$, $aL$, and $\sigma_s$ in separate component and magnitude families, with $m$ denoting the respective component or vector exponent. We provide a further summary of the meaning for each parameter in \autoref{tab:pdf_parameter_roles}.

\subsection{Moments}\label{sec:moment_model}
    The same change of variables gives moments that quantify power in the total fluctuations, and indeed, completely determine the distribution functions (in the usual moment-sense). For the component distribution,
    \begin{widetext}
    \begin{equation}
        \avg{|\partial_i\rho|^q}
        =
        \rho_0^q
        \int_{-\infty}^{\infty}
        e^{qs}a_i^q(s)
        \frac{
            \Gamma[(q+1)/2]\Gamma[m_i(s)-(q+1)/2]
        }
        {
            \sqrt{\pi}\Gamma[m_i(s)-1/2]
        }
        p_s(s)\,\mathrm{d}s ,
        \label{eq:fp_component_abs_moment}
    \end{equation}
    for $q>-1$ and $m_i(s)>(q+1)/2$, in addition to the normalization condition $m_i(s)>1/2$. For the magnitude,
    \begin{equation}
        \avg{|\grad\rho|^q}
        =
        \rho_0^q
        \int_{-\infty}^{\infty}
        e^{qs}a^q(s)
        \frac{
            \Gamma[(q+3)/2]\Gamma[m(s)-(q+3)/2]
        }
        {
            \Gamma(3/2)\Gamma[m(s)-3/2]
        }
        p_s(s)\,\mathrm{d}s ,
        \label{eq:fp_magnitude_moment}
    \end{equation}
    \end{widetext}
    for $q>-3$ and $m(s)>(q+3)/2$, in addition to $m(s)>3/2$. The moment exists only if these conditions hold for $p_s$-almost every $s$ and the remaining integral over $s$ converges. A normalized PDF can therefore have divergent moments (which we actually demonstrate in \autoref{fig:fp_density_gradient_parameter_sweep}), either through its conditional tails or through the density mixture. We ensure that at least the second moment exists in our PDFs, through the prior in our fits discussed in \autoref{sec:methods}. This is important, since physically we need to have a second moment to parameterize a light ray's random walk through the changing refractive index.

    For Gaussian $s$ with mean $-\sigma_s^2/2$ and variance $\sigma_s^2$,
    \begin{equation}
        \avg{e^{qs}}
        =
        \exp\left[\frac{q(q-1)}{2}\sigma_s^2\right].
        \label{eq:fp_lognormal_moment_factor}
    \end{equation}
    If $a$ and $m$ are constant, the modeled log-density gradient is independent of $s$, and this factor separates from the Pearson moment. The density gradient remains coupled to $s$ through $e^s$. The three-dimensional Pearson moment coefficient is
    \begin{equation}
        C_q(m)
        \equiv
        \frac{
            \Gamma[(q+3)/2]\Gamma[m-(q+3)/2]
        }
        {
            \Gamma(3/2)\Gamma[m-3/2]
        } .
        \label{eq:pearson_radial_moment_coefficient}
    \end{equation}
    For constant $(a,m)$, the magnitude moment is
    \begin{equation}
        \avg{|\grad\rho|^q}
        =
        \rho_0^q a^q C_q(m)
        \exp\left[\frac{q(q-1)}{2}\sigma_s^2\right].
        \label{eq:fp_magnitude_moment_lognormal}
    \end{equation}
    For $q=1$ and $q=2$, we obtain the mean magnitude and second moment. When finite, these give the variance $\mathrm{Var}(|\grad\rho|)=\avg{|\grad\rho|^2}-\avg{|\grad\rho|}^2$ explored in detail in \autoref{sec:results}.

    The model developed above connects the creation and deformation of log-density gradients to a statistical description of mass-density gradients. We obtain a stationary distribution for each gradient component, and account for density fluctuations when converting to mass-density gradients. With constant conditional parameters and a Gaussian log-density distribution, the resulting component model has three parameters controlling its scale, conditional tail shape, and density-mixing broadening via the log-density variance. We further utilize an isotropy assumption to construct the magnitude distribution (in a 3D volume) and provide analytic expressions for its moments. Because our stochastic model does not predict its parameters analytically, we calibrate these parameters using a suite of MHD simulations. We define the simulations and some of the diagnostics in the following section.
\section{Numerical simulations and diagnostics}\label{sec:methods}

    We use the simulations for both calibration and testing. For each simulation, we calculate $\grad\rho$ throughout the three-dimensional domain and construct volume-weighted component and magnitude PDFs from 51 snapshots. We fit the component PDFs with the model derived in \autoref{sec:theory}. We then use the fitted parameters, together with the isotropic construction described below, to predict the magnitude PDF and variance, and compare these predictions with measurements from the same simulations that were not included in the component fits.
 
\subsection{Equations and numerical method}
    To calibrate and test our models, we simulate driven, isothermal ideal MHD turbulence in triply-periodic domains of volume $L^3$,
    \begin{align}
        \partial_t\rho+\grad\cdot(\rho\bm{u}) &= 0,
        \label{eq:mhd_continuity}\\
        \partial_t(\rho\bm{u})
        &+\grad\cdot
        \left[
            \rho\bm{u}\otimes\bm{u}
            -\frac{\bm{B}\otimes\bm{B}}{4\pi}
        \right]
        \nonumber\\
        &+\grad\left(c_s^2\rho+\frac{B^2}{8\pi}\right)
        =
        \rho\bm{F},
        \label{eq:mhd_momentum}\\
        \partial_t\bm{B}-\grad\times(\bm{u}\times\bm{B}) &= 0,
        \label{eq:mhd_induction}\\
        \grad\cdot\bm{B} &= 0.
        \label{eq:mhd_divb}
    \end{align}
    Here $\bm{F}$ is the driving acceleration and $P=c_s^2\rho$ replaces an energy equation. We write $\bm{B}=B_0\hat{\bm{z}}+\delta\bm{B}$, where $B_0\hat{\bm{z}}$ is the imposed guide field. Initially, $(\rho,\bm{u},\delta\bm{B})=(\rho_0,\bm{0},\bm{0})$. We use $L=c_s=\rho_0=1$.

    We use a modified hybrid-precision \textsc{flash} code \citep{Fryxell2000,Dubey2008} with second-order PLM reconstruction with a MUSCL--Hancock predictor and HLL5R approximate Riemann solver \citep{Bouchut2010,Waagan2011,Federrath2021,Beattie2025Spectrum}. \citet{Beattie2022} and \citet{Sampson2023} describe the simulation ensemble used in some more detail, but we summarize further the setup below. Numerical dissipation, instead of physical viscosity, sets the small-scale cutoff (e.g., these are implicit large-eddy simulations; ILES). For this code, the numerical viscosity has been characterized in great detail in \citet{Shivakumar2025_numerical_viscosity}. Indeed, \citet{Grete2023_as_a_matter_of_range} showed, at the level of the turbulent fluxes, an ILES is equivalent to a converged visco-resistive simulation with visco-resistive coefficients being set by the discretization. Hence, based on \citet{Shivakumar2025_numerical_viscosity} we expect $\rm{Re} \approx \rm{Rm} = 2,\!000-3,\!000$, i.e., in a fully-developed state.

\subsection{Control parameters and sampling}
    With $u_{\rm rms}\equiv\avg{|\bm{u}|^2}_{\mathcal V}^{1/2}$ and $v_{A0}\equiv \frac{B_0}{\sqrt{4\pi\rho_0}}$, the two parameters that we change across the simulations are 
    \begin{equation}
        \Msonic\equiv \frac{u_{\rm rms}}{c_s},
        \qquad
        \MA\equiv \frac{u_{\rm rms}}{v_{A0}}.
        \label{eq:simulation_control_parameters}
    \end{equation}
    For each nominal target pair $(\Msonic,\MA)$, we set $B_0=c_s\sqrt{4\pi\rho_0}\,\Msonic/\MA$. The realized Mach numbers fluctuate with $u_{\rm rms}$, and \autoref{tab:fp_parameter_summary} reports their temporal medians and intervals.

    We use the stochastic acceleration of \citet{Beattie2022} and \citet{Sampson2023}, based on spectral Ornstein--Uhlenbeck forcing \citep{EswaranPope1988} and implemented in \textsc{TurbGen} \citep{FederrathEtAl2010,Federrath2022TurbulenceGenerator}. At $t_n=n\Delta t$, the unprojected Fourier coefficient $\bm{\xi}_n(\bm{k})$ follows the exact discrete Ornstein--Uhlenbeck update
    \begin{align}
        \xi_{i,n+1}(\bm{k})
        &=
        f\,\xi_{i,n}(\bm{k})
        +
        \sqrt{1-f^2}\,\sigma_{\rm OU}\,
        \eta_{i,n}(\bm{k}),
        \label{eq:forcing_ou_process}\\
        f&=\exp(-\Delta t/t_0),\\
        \avg{\eta_{i,n}(\bm{k})\eta_{j,m}^*(\bm{k}')}
        &=
        \delta_{ij}\delta_{nm}\delta_{\bm{k}\bm{k}'} .
    \end{align}
    Here $\Delta t=t_0/10$, $\eta_{i,n}$ is a zero-mean, unit-variance complex Gaussian variate, and $\sigma_{\rm OU}^2$ is the stationary variance of $\xi_i$. We draw noise on independent Fourier modes and impose $\bm{\xi}_n(-\bm{k})=\bm{\xi}_n^*(\bm{k})$ to make the acceleration real.

    The envelope $\mathcal{A}(k)$ sets the individual-mode amplitudes over $1\leq|\bm{k}L/(2\pi)|\leq3$, producing a parabolic shell-power spectrum concentrated near $|\bm{k}L/(2\pi)|=2$. This sets $\ell_0=L/2$, and we adjust the amplitude to reach the target $u_{\rm rms}$ and $\Msonic$. The target $u_{\rm rms}=\Msonic c_s$ fixes the OU correlation time,
    \begin{equation}
        t_0
        =
        \frac{\ell_0}{u_{\rm rms}}
        =
        \frac{L}{2\Msonic c_s}.
    \label{eq:forcing_correlation_time}
    \end{equation}
    With $t_{\rm cor}=t_0$ and $t_{\rm out}=\ell_0/u_{\rm rms}$, the nominal Strouhal number is $\mathrm{St}\equiv t_{\rm cor}/t_{\rm out}=t_0/(\ell_0/u_{\rm rms})=1$. The forcing projection tensor is
    \begin{equation}
        P_{ij}^{\zeta}(\bm{k})
        =
        \zeta\delta_{ij}
        +
        (1-2\zeta)\frac{k_i k_j}{k^2}.
    \end{equation}
    Here $k=|\bm{k}|$ and $\delta_{ij}$ is the Kronecker delta. We use the natural mixture $\zeta=1/2$, for which $P_{ij}^{\zeta}=\delta_{ij}/2$. The two transverse degrees of freedom together carry twice the forcing power of the longitudinal degree of freedom \citep{FederrathEtAl2008,Federrath2009,FederrathEtAl2010,Beattie2022,Sampson2023}. The projected acceleration is $\widehat{F}_i(\bm{k},t_n)=\mathcal{A}(k)P_{ij}^{\zeta}(\bm{k})\xi_{j,n}(\bm{k})$.

    The PDF and variance analyses use
    \begin{align}
        \Msonic &\in \{0.5,\,2,\,4,\,10\},\\
        \MA &\in \{0.1,\,0.5,\,1,\,2,\,4,\,6,\,8,\,10\},
        \label{eq:simulation_parameter_grid}
    \end{align}
    for 32 simulations, all with $576^3$ cells. The component and magnitude PDF figures and parameter-control plot show the 20-simulation subset $\MA\in\{0.1,2,4,6,10\}$. \autoref{tab:fp_parameter_summary} and the variance calculations include all 32. Each run spans $10\,t_0$, and we sample the last $5\,t_0$ with 51 snapshots, which are in a statistically stationary state \citep[see the full time-evolution in ][]{Beattie2022,Sampson2023}, for every statistic used in this study. Hence, unless stated, every measurement we make comes from taking the median and percentiles across the stationary 51 snapshots.

\begin{figure*}[!t]
    \centering
    \includegraphics[width=\linewidth]{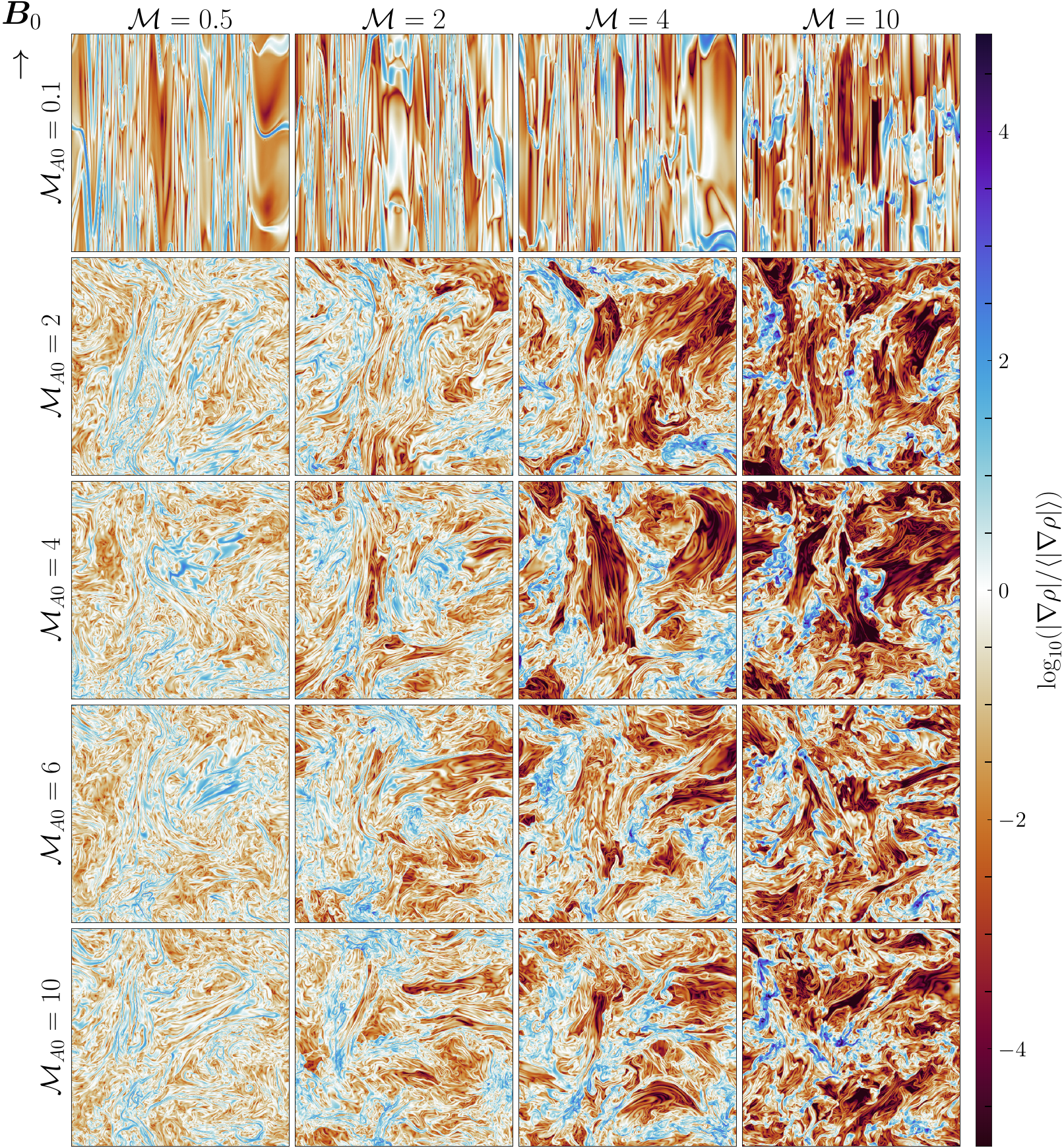}
    \caption{Panels show $\log_{10}[|\grad\rho|/\avg{|\grad\rho|}]$ at $t/t_0=5$ for the 20-simulation subset, with $\avg{\cdot}$ denoting a volume average. Each panel shows an $x$--$z$ slice through the $y$ midplane, with $\bm{B}_0=B_0\hat{\bm{z}}$ vertical. Columns span nominal $\Msonic=0.5$--$10$, and rows span nominal $\MA=0.1$--$10$. Increasing $\Msonic$ raises the contrast and intermittency, while decreasing $\MA$ strengthens magnetic organization and anisotropy. \autoref{fig:fulldensgradmidplane=z} shows the plane perpendicular to $\bm B_0$. Both orientations show that $\grad\rho$ is a collection of intermittent structures.}
    \label{fig:grad_midplanes_sidebyside}
\end{figure*}

\subsection{Fitting the component PDFs}
\label{sec:gradient_pdf_inference}

    We fit the volume-weighted component PDFs for $g_i=L\partial_i\rho/\rho_0$, with $i\in\{x,y,z\}$, then predict the PDF of $y=\ln(L|\grad\rho|/\rho_0)$ without fitting magnitude data. Each fit uses the pointwise temporal median, with temporal percentiles describing variability across the 51 turbulent realizations. We take $a_i$ and $m_i$ to be constant in $s$, adopt the Gaussian $p_s$ in \autoref{sec:theory}, and infer $\sigma_{s,i}$ jointly with $(a_i,m_i)$. The fitted $\sigma_{s,i}$ may absorb a non-Gaussian $p_s$ or $s$-dependent $(a_i,m_i)$ \citep{Hopkins2013,MoczBurkhart2019,Beattie2022Intermittency,Scannapieco2024}. We summarize the meaning of each of the fit parameters in \autoref{tab:pdf_parameter_roles}. We evaluate the $s$ integral with 64-point Gauss--Hermite quadrature and propagate the posteriors to component averages and radial predictions in \autoref{sec:component_to_magnitude}.

    Large $a_i$ and $m_i$ are nearly degenerate at fixed $D_i=a_i^2/m_i$. We therefore sample $D_i$ and $\eta_i=m_i^{-1}$, with
    \begin{align}
        D_i \equiv \frac{a_i^2}{m_i},
        \qquad
        \eta_i \equiv \frac{1}{m_i},\\
        \qquad
        a_i=\left(\frac{D_i}{\eta_i}\right)^{1/2},
        \qquad
        m_i=\eta_i^{-1}.
        \label{eq:D_eta_transform}
    \end{align}
    For $p_{50,j}$ denoting the temporal median in bin $j$, with corresponding percentiles $p_{16,j}$ and $p_{84,j}$, we divide all three temporal profiles by the integral of the median over the sampled grid, and retain the model's full-domain normalization, and define $R_j\equiv\log_{10}p_{\rm mod,j}-\log_{10}p_{50,j}$. We use the temporal width on the side of $p_{50,j}$ containing the model,
    \begin{equation}
        \epsilon_j=
        \begin{cases}
        \max\!\left(\log_{10} p_{50,j}-\log_{10} p_{16,j},\epsilon_{\rm max}\right),
            &R_j<0,\\[3pt]
        \max\!\left(\log_{10} p_{84,j}-\log_{10} p_{50,j},\epsilon_{\rm max}\right),
            &R_j\geq0,
        \end{cases}
        \label{eq:gradient_pdf_asymmetric_scale}
    \end{equation}
    with $\epsilon_{\rm max} = 0.035$ (determined by experimentation for what gave the most stable fits) and the working likelihood
    \begin{equation}
        \ln\mathcal{L}(D,\eta,\sigma_s)
        =-\frac{1}{2}\sum_j
        \left[
            \frac{R_j^2}{\epsilon_j^2}
            +\ln\!\left(2\pi\epsilon_j^2\right)
        \right].
        \label{eq:gradient_pdf_likelihood}
    \end{equation}
    We retain bins with $p_{50,j}\geq10^{-6}\max_jp_{50,j}$, subject to a minimum of eight finite bins. Fitting $\log_{10} p$ balances the peak and resolved wings, while \autoref{eq:gradient_pdf_asymmetric_scale} weights bins by temporal variability.

    In box units, the priors are log-uniform over $10^{-20}<D_iL^2<10^{20}$ and $10^{-4}<\sigma_{s,i}<5$, and uniform over $10^{-6}<\eta_i<2/3$, equivalent to $3/2<m_i<10^6$. Sampling $\ln\eta_i$ adds $\ln\eta_i$ to the log prior, whereas the log-uniform priors need no additional term in logarithmic coordinates. The bound $m_i>3/2$ gives a finite second moment for each component and, through \autoref{eq:component_to_vector_map}, a finite magnitude variance, all of which are important for utilizing our PDFs for doing physics.

    We sample $(\ln(D_iL^2),\ln\eta_i,\ln\sigma_{s,i})$ with the ensemble sampler \textsc{emcee} \citep{GoodmanWeare2010,ForemanMackey2013}. The MCMC walkers explore the three-dimensional model-parameter space for each component fit. The fitted PDFs are constructed from three-dimensional simulation fields, with the $x$ and $y$ directions perpendicular to the imposed mean magnetic field and the $z$ direction parallel to it. No line-of-sight projection is applied in these fits. Each component fit uses 80 walkers for 50,000 steps. We discard the first 25,000 steps and retain every tenth state, yielding 200,000 correlated posterior draws per fit. We retain a subset of 5,000 joint draws in the parameter caches for subsequent uncertainty propagation. We transform each joint draw through \autoref{eq:D_eta_transform} and report the median and 16\textsuperscript{th}--84\textsuperscript{th} percentiles of $(a_i,m_i,\sigma_{s,i})$. Normalization and interpolation correlate fitted bins, but \autoref{eq:gradient_pdf_likelihood} neglects these covariances and uses temporal scatter rather than the median's sampling error. The resulting intervals are conditional on this weighting, a Gaussian $p_s$, constant Pearson parameters, and the derivative and binning choices.

\begin{figure*}[!t]
    \centering    \includegraphics[width=\linewidth,height=0.82\textheight,keepaspectratio]{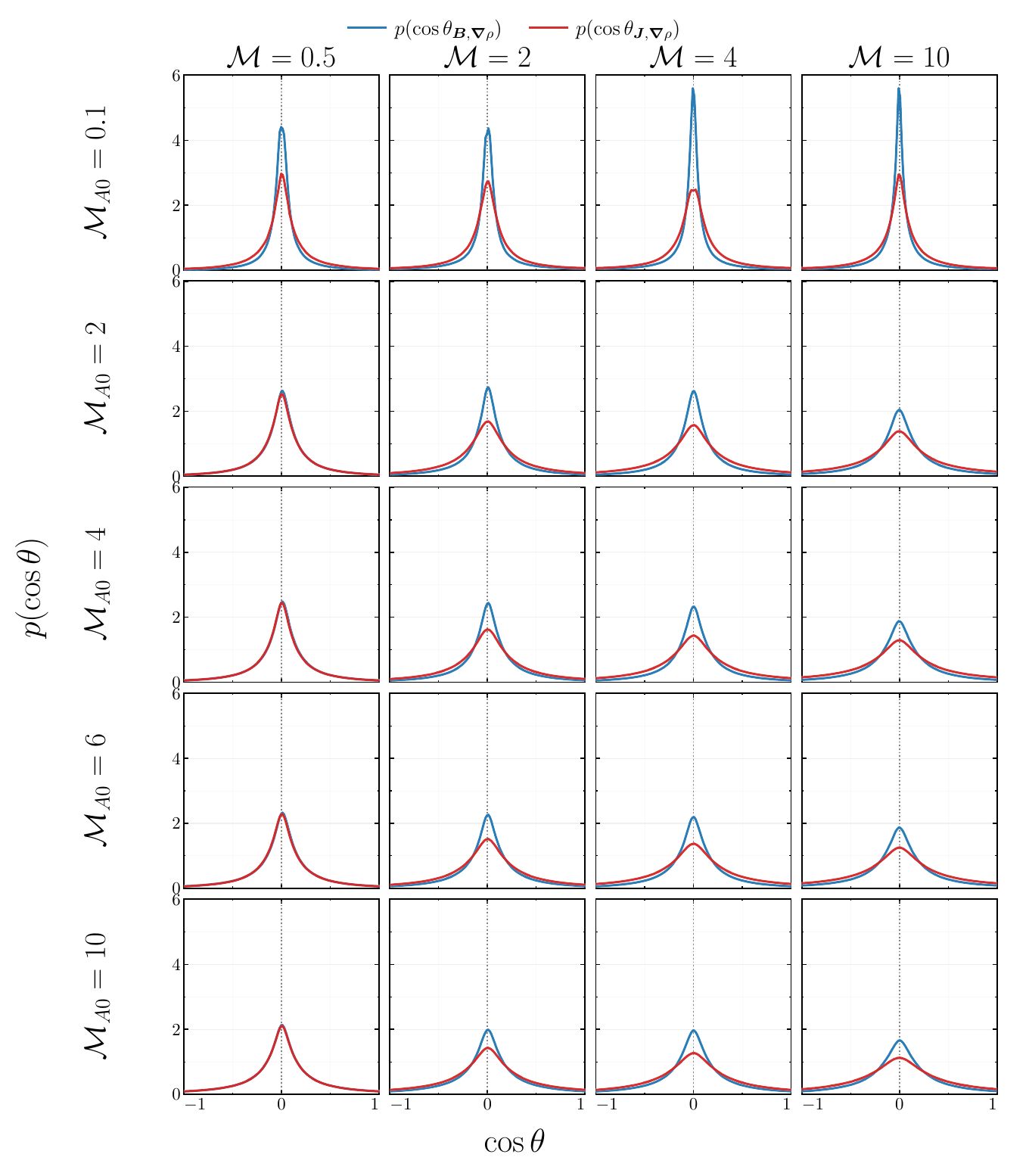}
    \caption{The alignment of the Lorentz force with the density gradients. Blue and red curves show the volume-weighted PDFs of $\mu_B$ and $\mu_J$ (\autoref{eq:gradient_alignment_cosines}), respectively, for the 20-simulation subset. Columns run from lower to higher nominal $\mathcal{M}$, and rows run from lower to higher nominal $\mathcal{M}_{A0}$. The dotted line at $\mu=0$ marks perpendicularity, while isotropic orientations give $p(\mu)=1/2$. Both PDFs peak near zero, showing that magnetic fields and currents preferentially lie within density isosurfaces, suggesting that the mean population of $\grad\rho$ structures exists in force balance, $\grad\rho \propto \bm{J}\times \bm{B}$.}
    \label{fig:B_J_gradrho_alignment}
\end{figure*}

\subsection{Predicting the magnitude PDF}
\label{sec:component_to_magnitude}
    For each realization, we draw independently from the joint $x$-, $y$-, and $z$-component posteriors and define
    \begingroup
    \allowdisplaybreaks[4]
    \begin{align}
        a_{\rm mag}
        &\equiv \frac{a_x+a_y+a_z}{3},\\
        m_{\rm mag}
        &\equiv \frac{m_x+m_y+m_z}{3},\\
        \sigma_{s,{\rm mag}}
        &\equiv
        \frac{\sigma_{s,x}+\sigma_{s,y}+\sigma_{s,z}}{3}.
        \label{eq:component_parameter_average}
    \end{align}
    \endgroup
    We utilize these parameter averages for plotting against plasma parameters in the following results section. In \autoref{tab:fp_parameter_summary} we report the median and 16\textsuperscript{th}--84\textsuperscript{th} percentiles of 5,000 realizations.

    Because the anisotropy can be quite large between  $(x,y)$ and $z$ parameters, for the magnitude PDF we instead assume a purely isotropic $\grad s$ that uses the $x$ coordinate parameter estimate (note that the direction of the cascade is mostly in the perpendicular direction to the $\bm{B}_0$; \citealt{Schekochihin2022_mhd_turbulence}). At fixed $s$, its Pearson kernel is
    \begin{equation}
        p_3(\grad s\mid s)
        \propto
        \left(1+\frac{|\grad s|^2}{a_3^2}\right)^{-m_3},
    \end{equation}
    and integration over the two transverse components gives
    \begin{equation}
        p_1(\partial_i s\mid s)
        \propto
        \left(1+\frac{(\partial_i s)^2}{a_3^2}\right)^{-(m_3-1)}.
    \end{equation}
    The subscripts 1 and 3 label the distribution dimension, not spatial directions. For this isotropic Pearson parent, the exact parameter map is
    \begin{align}
        m_3&=m_1+1,
        \qquad
        a_3=a_1,
        \nonumber\\
        \eta_3&=\frac{\eta_1}{1+\eta_1},
        \qquad
        D_3=\frac{D_1}{1+\eta_1}.
        \label{eq:component_to_vector_map}
    \end{align}
    The same map holds when we apply $\partial_i\rho=\rho_0e^s\partial_i s$ and marginalize over a common $p_s$.

\subsection{Predicting the magnitude variance}
\label{sec:gradient_magnitude_variance_prediction}

    This comparison tests whether parameters inferred from the component PDFs also reproduce the directly measured variance of the gradient magnitude, without fitting that variance. We evaluate the theoretical moment expressions using the mapped parameters from \autoref{sec:component_to_magnitude} and compare them with the variance measured separately in each simulation snapshot. For each snapshot, we measure $\mathrm{Var}(|\grad\rho|)=\avg{|\grad\rho|^2}_{\mathcal V}-\avg{|\grad\rho|}_{\mathcal V}^{\,2}$ without normalizing by $\avg{|\grad\rho|}_{\mathcal V}^2$. We report the median and 16\textsuperscript{th}--84\textsuperscript{th} temporal percentiles across 51 snapshots. Substituting $q=1$ and $q=2$ into \autoref{eq:fp_magnitude_moment_lognormal}, with $C_q(m)$ defined in \autoref{eq:pearson_radial_moment_coefficient}, gives
    \begin{equation}
        \mathrm{Var}(|\grad\rho|)
        =
        \rho_0^2a^2
        \left[
            C_2(m)e^{\sigma_s^2}-C_1^2(m)
        \right],
        \qquad m>\frac{5}{2}.
        \label{eq:analytical_gradient_magnitude_variance}
    \end{equation}
    Here $a=a_3$ and $m=m_3$ are the mapped radial parameters, not the component averages in \autoref{eq:component_parameter_average}. The lognormal factor is $1$ for $q=1$ and $e^{\sigma_s^2}$ for $q=2$. In box units, its dimensionless form is $\mathrm{Var}(|\grad\rho|)/(\rho_0/L)^2$.

    At fixed $\MA$, we linearly interpolate $\ln a_3$, $\ln(m_3-5/2)$, and $\sigma_s^2$ in $\ln\Msonic$ for each posterior realization. This preserves $a_3>0$ and $m_3>5/2$ between sampled Mach numbers without fitting an independent scaling law. At the four simulated Mach numbers, the absolute relative error is
    \begin{equation}
        \varepsilon_{\rm rel}
        \equiv
        \left|
        \frac{\mathrm{Var}_{\rm model}(|\grad\rho|)}
             {\mathrm{Var}_{\rm data}(|\grad\rho|)}
        -1
        \right|.
        \label{eq:variance_relative_error}
    \end{equation}
    At each simulated point, we pair every model draw with an independently resampled value from the 51-snapshot variance series. Each inset point and its error bar give the median and 16\textsuperscript{th}--84\textsuperscript{th} percentiles of the resulting $\varepsilon_{\rm rel}$. 

\section{Results}
\label{sec:results}
\begin{figure*}[!tp]
    \centering    \includegraphics[width=\linewidth,height=0.90\textheight,keepaspectratio]{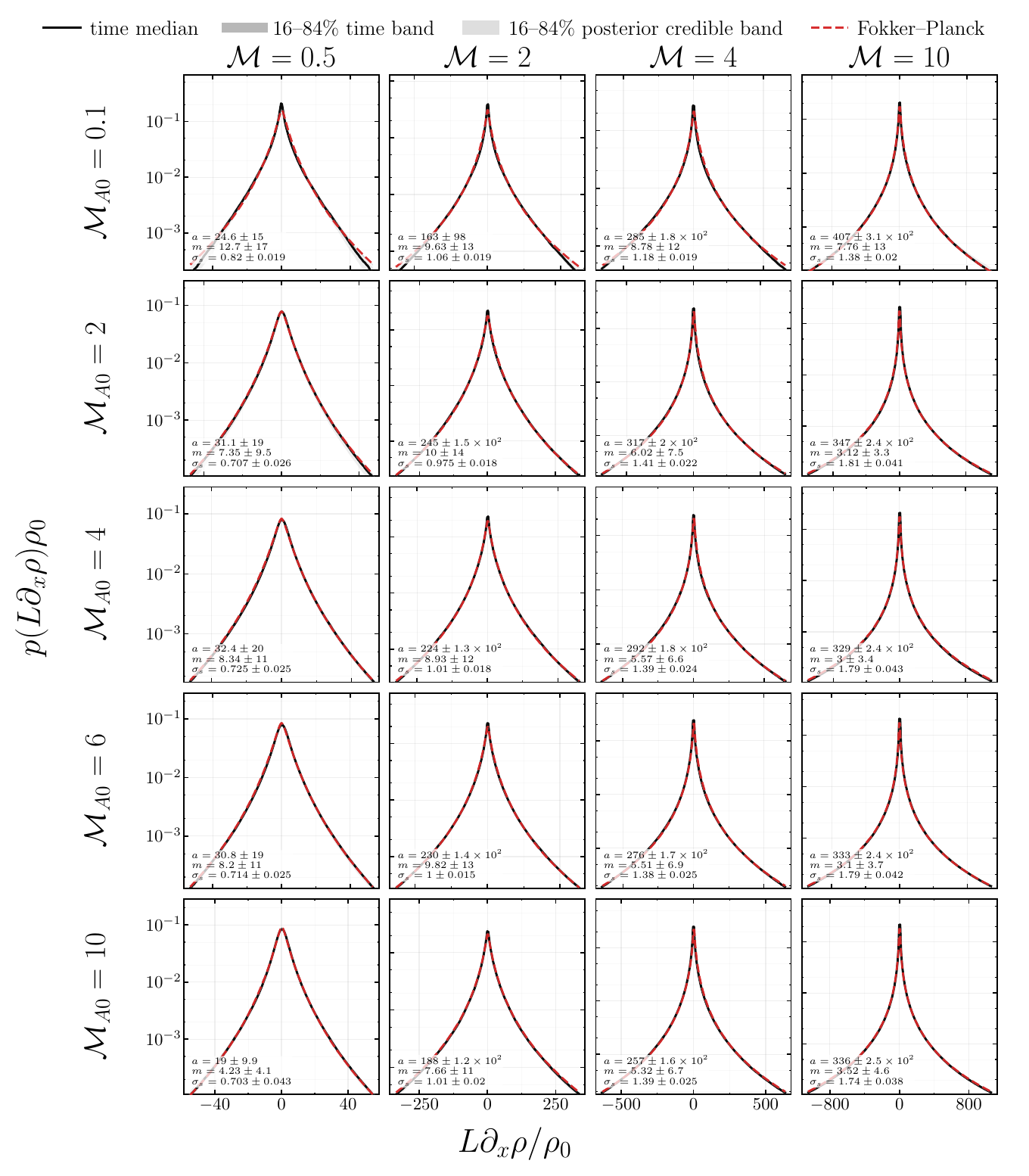}
    \caption{Panels show PDFs of the guide-field-perpendicular component $g_x\equiv L\partial_x\rho/\rho_0$ for the 20-simulation subset. Columns run from lower to higher nominal $\mathcal{M}$, and rows run from lower to higher nominal $\mathcal{M}_{A0}$. Black curves show the pointwise temporal median of 51 snapshot PDFs, and dark-grey bands span their 16\textsuperscript{th}--84\textsuperscript{th} percentiles. Red dashed curves show the marginalized model evaluated at the posterior-median $(a_x,m_x,\sigma_{s,x})$, and light-grey bands span its pointwise 16\textsuperscript{th}--84\textsuperscript{th} posterior percentiles. \autoref{sec:gradient_pdf_inference} defines the inference. Annotations report posterior medians and half-widths of the central 68\% intervals, with scale $a_xL$. The model reproduces the component-wise distribution functions extremely well. \autoref{fig:fp_drho_z_atlas} shows the parallel component.}
    \label{fig:fp_drho_x_atlas}
\end{figure*}

\subsection{Morphology and alignment of $\grad\rho$}
\label{sec:morphology_alignment_results}

    In this section we explore the qualitative structure and quantitative alignment of the density gradients, probing the organization of the gradients in the plasma.

    \autoref{fig:grad_midplanes_sidebyside} shows that by increasing $\Msonic$ from $0.5$ to $10$ the contrast in $|\grad\rho|/\avg{|\grad\rho|}$ increases, with the production of narrower, more intermittent interfaces. Indeed, qualitatively, in general we observe that $\grad\rho$ is dominated by structures, as previously shown in \citet{Kempski2024ESE}, rather than being associated with individual turbulent eddies. At fixed $\Msonic$, decreasing $\MA$ from $10$ to $0.1$ strengthens the organization by $\bm{B}_0$ and increases global anisotropy. \autoref{fig:fulldensgradmidplane=z} shows the complementary plane perpendicular to $\bm B_0$.

    To understand how the gradients are structured with respect to the Lorentz force we measure the relative orientations between $\grad\rho$, $\bm{B}$, and $\bm{J}$,
    \begin{align}
        \mu_B
        \equiv
        \cos\theta_{B,\grad\rho}
        =
        \frac{\bm{B}\cdot\grad\rho}
        {|\bm{B}|\,|\grad\rho|},\\
        \mu_J
        \equiv
        \cos\theta_{J,\grad\rho}
        =
        \frac{\bm{J}\cdot\grad\rho}
        {|\bm{J}|\,|\grad\rho|},
        \label{eq:gradient_alignment_cosines}
    \end{align}
    where $\bm{B}$ is the local total field and $\bm{J}\equiv\grad\times\bm{B}$ is proportional to the current density. We form a volume-weighted PDF for each snapshot, and calculate pointwise temporal percentiles. \autoref{fig:B_J_gradrho_alignment} shows the pointwise temporal median over 51 snapshots, with the 16\textsuperscript{th}--84\textsuperscript{th} bands omitted for clarity.

    Isotropic orientations would give $p(\mu)=1/2$ on $-1\leq\mu\leq1$, which we do not find in the data. Instead, all measured PDFs are nearly symmetric and peak near $\mu=0$, indicating that magnetic fields and currents preferentially lie on density isosurfaces. At $\MA=0.1$, $p(\mu_B)$ is narrower than $p(\mu_J)$ at every $\Msonic$ and narrows further for $\Msonic=4$--$10$. At $\Msonic=0.5$ and $\MA\geq2$, the two PDFs are similar. They separate again as $\Msonic$ increases.

    As we discussed in \autoref{sec:intro}, we interpret these orientations in the framework of isothermal force balance,
    \begin{equation}
        \frac{\bm{J}\times\bm{B}}{4\pi}
        \simeq
        \grad P
        =
        c_s^2\grad\rho .
        \label{eq:isothermal_current_pressure_balance}
    \end{equation}
    This balance requires both $\bm{B}\cdot\grad\rho\simeq0$ and $\bm{J}\cdot\grad\rho\simeq0$. Intense-current regions form ribbon-like sheets (current sheets) in reduced-MHD simulations at similar resolutions \citep{ZhdankinEtAl2013CurrentSheets}. These results support that there exists a population of coupled density gradients and current sheets that on average  exist in local equilibrium within the turbulent plasma, regardless of the $\Msonic$ and $\MA$. This means that the organization of the density gradients is quite universal under a large range of different plasma parameters, and that equilibria may spontaneously be generated in these chaotic flows.

    \begin{figure*}[!tp]
        \centering
        \includegraphics[width=\linewidth]{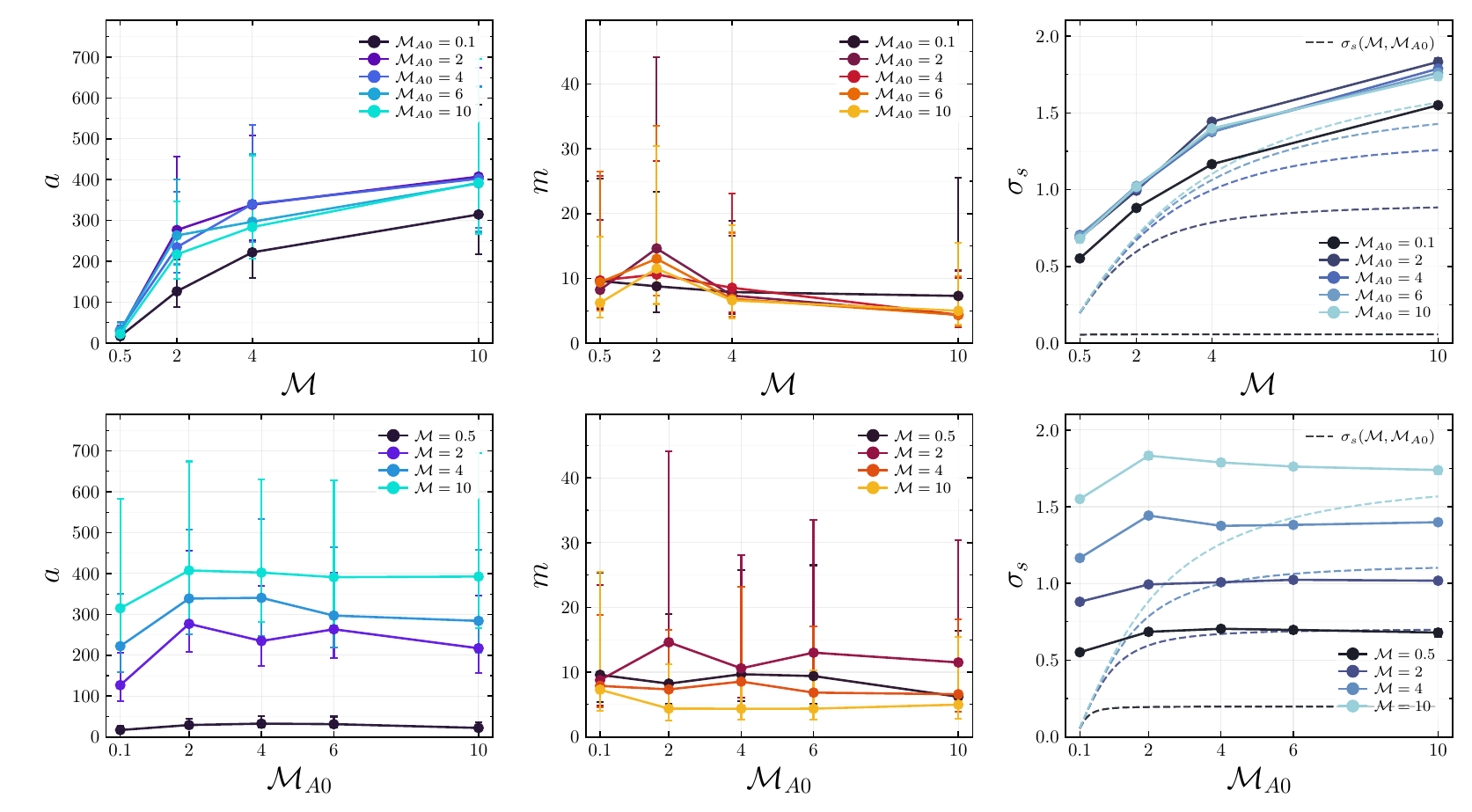}
        \caption{Panels show the arithmetic component averages $(a_{\rm mag}L,m_{\rm mag},\sigma_{s,{\rm mag}})$ for the 20-simulation subset. The top row varies nominal $\mathcal{M}$ at fixed $\mathcal{M}_{A0}$, and the bottom row varies nominal $\mathcal{M}_{A0}$ at fixed $\mathcal{M}$. Points mark medians, and error bars span the 16\textsuperscript{th}--84\textsuperscript{th} percentiles of the averages defined by \autoref{eq:component_parameter_average}. The error bars propagate within-fit posterior uncertainty but exclude directional-pool resampling. These averages are not radial-distribution parameters. Dashed curves show the theoretical ($\MA \gtrsim 2$) density-variance relation in \autoref{eq:molina_sigma_s_model} for $b=0.4$ \citep{Molina2012} and do not enter the inference. Because $\sigma_{s,{\rm mag}}$ is inferred from gradient marginals, its difference from the dashed relation is not a direct density-variance residual.}
        \label{fig:fp_parameter_controls}
    \end{figure*}

\subsection{Component PDFs of $\partial_i\rho$}
\label{sec:component_pdf_results}
    We now turn to the component PDFs to test the stationary PDF model while retaining the directional information absent from $|\grad\rho|$. With $\bm{B}_0=B_0\hat{\bm{z}}$, $\partial_x\rho$ measures variation across the guide field and $\partial_z\rho$ along it. \autoref{fig:fp_drho_x_atlas} shows a 20-simulation subset for the $x$ component and \autoref{fig:fp_drho_z_atlas} shows the $z$ component in \autoref{app:extrafigs}.

    The measured PDFs are nearly symmetric, with a narrow central peak and extended, extreme non-Gaussian wings, a classical signature of intermittent structures \citep{BoldyrevGwinn2003Levy,Sampson2023}. Their support broadens with $\Msonic$ and reaches $|L\partial_x\rho/\rho_0|\sim10^3$ in the most supersonic simulations. The posterior-median model follows the temporal median almost perfectly through the resolved probability range. Directional differences are strongest at $\MA=0.1$. The posterior medians $\widetilde a_i$ give $\widetilde a_x/\widetilde a_z\simeq(39, 49, 37, 11)$ at $\Msonic\in\left\{0.5,2,4,10\right\}$. At $\Msonic=0.5,\,\MA=0.1$, the fits give $\sigma_{s,x}\simeq0.82$ and $\sigma_{s,z}\simeq1.6\times10^{-3}$. At $\Msonic = 2,\,\MA = 0.1$, the parallel posterior presses against the imposed lower bound $m_z>3/2$ for finite component variance. The boundary-proximity criterion in \autoref{tab:fp_parameter_summary} also flags the parallel fits at $(\Msonic,\MA) = (4, 0.1)$, $(10, 0.1)$, and $(10, 0.5)$. These differences show how the marginal fits redistribute PDF width among $(a_i,m_i,\sigma_{s,i})$ due to the flow anisotropy.

    For $\MA\geq2$, the perpendicular and parallel posteriors are more similar and often overlap within their broad $a_i$ and $m_i$ intervals. Their greater similarity is consistent with weaker guide-field organization as turbulent magnetic fluctuations become dynamically competitive with the mean field \citep{Beattie2019,Beattie2021,Beattie2022Intermittency}.
    \begin{table}[t]
    \centering
    \caption{Roles of the component-PDF parameters, assumed independent of $s$. Effects refer to increasing one parameter while holding the other two fixed. See \autoref{fig:fp_density_gradient_parameter_sweep} for a visualization of the parameter evolution on the PDF.}
    \label{tab:pdf_parameter_roles}
    \begin{tabular}{ll}
        \toprule
        \toprule
        Parameter & Effect on the PDF \\
        \midrule
        $a$ & Sets the $\partial_i\rho$ scale. \\
        & Increasing $a$ stretches the PDF \\
        & toward larger absolute gradients \\
        & and lowers its central peak, \\
        & without changing its \\
        & rescaled shape. \\[0.6em]
        $m$ & Controls the tail exponent. \\
        & Increasing $m$ steepens the \\
        & asymptotic tails, \\
        & $p(\partial_i\rho)\propto|\partial_i\rho|^{-2m}$, \\
        & and narrows the distribution. \\[0.6em]
        $\sigma_s$ & Sets the spread of density \\
        & multipliers $e^s$. Increasing \\
        & $\sigma_s$ produces a higher central \\
        & peak and broader wings by \\
        & mixing a wider range of gradient \\
        & scales, while preserving the \\
        & asymptotic exponent set by $m$. \\
        \bottomrule
        \bottomrule 
    \end{tabular}
\end{table}

    \begin{figure*}[!tp]
        \centering        \includegraphics[width=\linewidth,height=0.90\textheight,keepaspectratio]{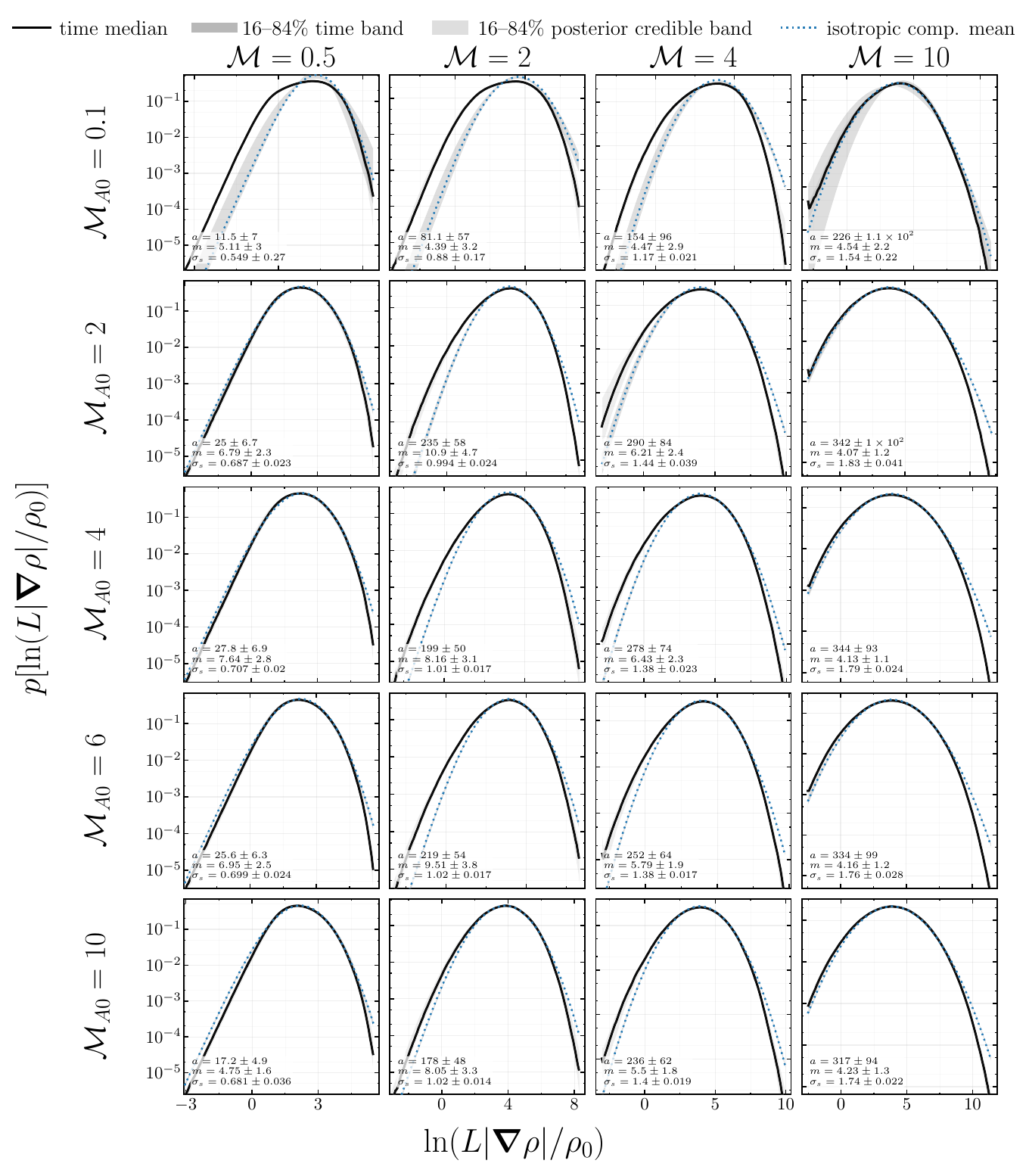}
        \caption{Panels show PDFs of $y\equiv\ln(L|\grad\rho|/\rho_0)$ for the 20-simulation subset, with $L=1$. Columns run from lower to higher nominal $\mathcal{M}$, and rows run from lower to higher nominal $\mathcal{M}_{A0}$. Black curves show the pointwise temporal median of 51 snapshot PDFs, and dark-grey bands span their 16\textsuperscript{th}--84\textsuperscript{th} percentiles. Blue dotted curves show the radial prediction, which is not fitted to these data. Light-grey bands span the 16\textsuperscript{th}--84\textsuperscript{th} propagated percentiles and include within-fit posterior uncertainty and directional-resampling spread. Annotations report $(a_3L,m_3,\sigma_s)$. The model works very well across all of the $\Msonic$ and $\MA$, with the largest deviation shown in the high-magnetization, low-$|\grad\rho|$ tails.}
        \label{fig:fp_gradrho_magnitude_atlas}
    \end{figure*}

   \begin{figure*}[!tp]
        \centering
    \includegraphics[width=\linewidth,height=0.82\textheight,keepaspectratio]{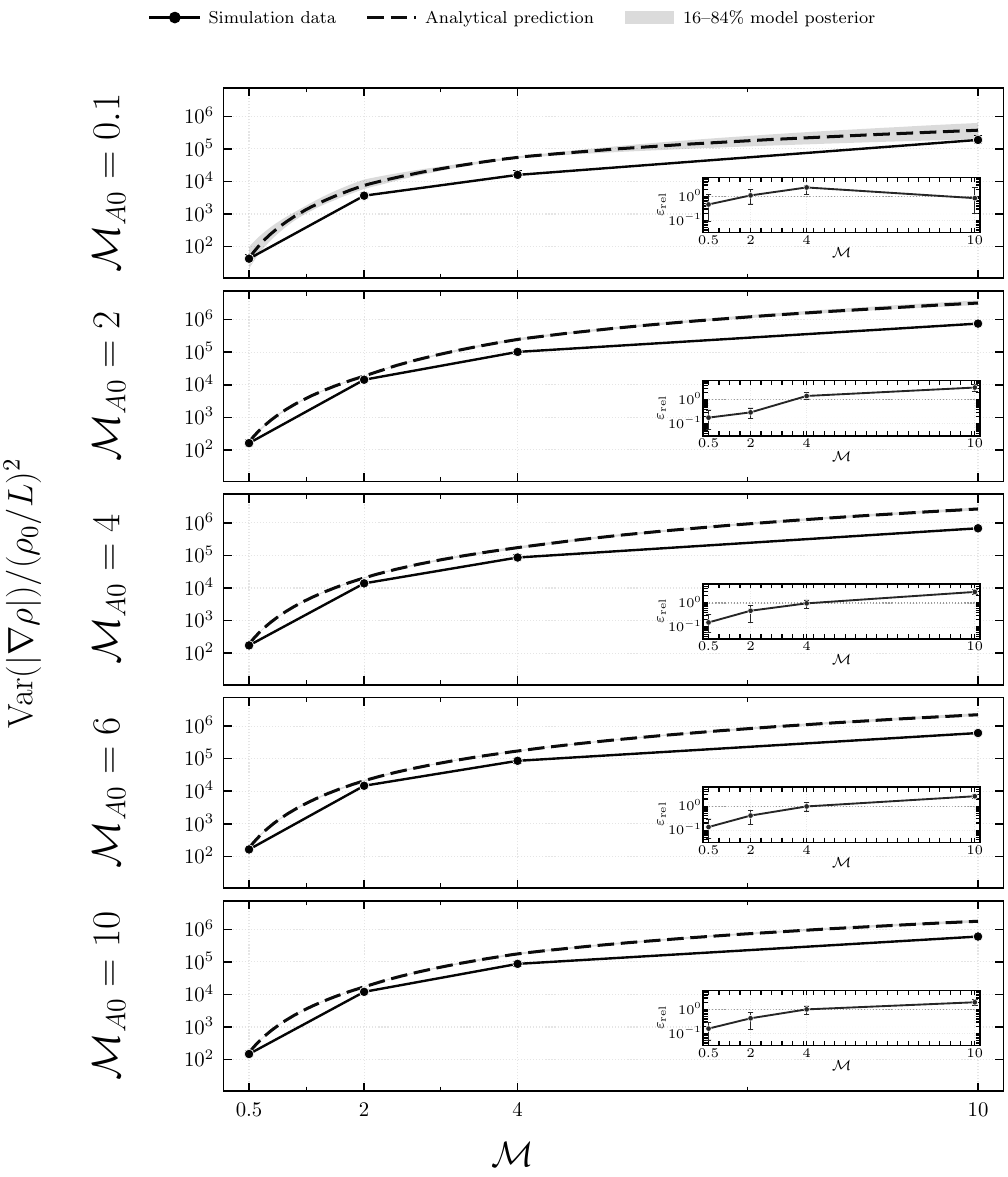}
        \caption{Panels show the variance of the $|\grad\rho|$ versus $\Msonic$ for the 20-simulation subset. Rows show $\mathcal{M}_{A0}=0.1$, $2$, $4$, $6$, and $10$. Solid curves and points show the temporal median from the simulated $|\grad\rho|$ fields, and error bars span the 16\textsuperscript{th}--84\textsuperscript{th} snapshot percentiles. Dashed curves show the pointwise median predicted by \autoref{eq:analytical_gradient_magnitude_variance}, and light-grey bands span the corresponding 16\textsuperscript{th}--84\textsuperscript{th} percentiles. The bands propagate within-fit posterior uncertainty and the variance from the different $\grad\rho$ directions through \autoref{eq:component_to_vector_map}. Smooth curves interpolate between simulations and are not fitted power laws. Insets show the median $\varepsilon_{\rm rel}$ from \autoref{eq:variance_relative_error} and its 16\textsuperscript{th}--84\textsuperscript{th} percentiles after independently pairing each prediction with a resampled value from the 51-snapshot variance series. The supersonic overprediction by factors of two most likely comes from the Gaussian $s$ PDF model (a standard assumption for modeling supersonic turbulence, e.g., \citealt{Beattie2022Intermittency}). \label{fig:raw_variance_powerlaw}}
    \end{figure*}

\subsection{Component-averaged parameters across the plasma controls}\label{sec:fp_parameter_results}

    \autoref{fig:fp_parameter_controls} shows the arithmetic component averages $(a_{\rm mag},m_{\rm mag},\sigma_{s,{\rm mag}})$ for the 20-simulation subset, and \autoref{tab:fp_parameter_summary} reports all 32 simulations. These are the descriptive summaries defined in \autoref{eq:component_parameter_average}. The intervals propagate within-fit posterior uncertainty but exclude the directional resampling used for the radial prediction in \autoref{sec:component_to_magnitude}.

    The component-averaged scale depends most strongly on compressibility, i.e. $\Msonic$. Across the eight magnetizations, the reported medians at $\Msonic=4$ and $10$ exceed those at $\Msonic=0.5$ by factors $9.7$--$20$ and $12$--$33$, respectively. The dependence on $\MA$ is non-monotonic. The complete grid gives its largest median scale at $\MA=1$ for both $\Msonic=4$ and $10$, with a secondary maximum at $\MA=8$, while the $\MA=0.1$ sequence remains lower at high $\Msonic$.
    
    The median $m_{\rm mag}$ values span approximately $3.4$--$18.3$ and show no universal dependence on either control. Seven of the eight magnetization sequences peak at $\Msonic=2$ or $4$, but their broad intervals commonly overlap. For an individual component, smaller $m_i$ gives a heavier conditional Pearson tail and greater moment sensitivity.

    For comparison, we use the magnetized isothermal density-variance relation of \citet{Molina2012} with $b=0.4$,
    \begin{align}
        \sigma_s^2(\Msonic,\MA)
        &=
        \ln\left[
            1+b^2\Msonic^2\frac{\beta_0}{\beta_0+1}
        \right],
        \label{eq:molina_sigma_s_model}\\
        \beta_0
        &=
        2\left(\frac{\MA}{\Msonic}\right)^2 .
    \end{align}
    Here $b$ is the forcing parameter and $\beta_0$ is the mean-density gas-to-guide-field magnetic-pressure ratio. The relation assumes $B\propto\rho^{1/2}$. \citet{Molina2012} tested this relation in super-Alfv\'enic turbulence, but strong anisotropy limits its use in the trans- and sub-Alfv\'enic regimes \citep[see ][]{Beattie2021}. We therefore use it only as a fiducial comparison, not in the PDF inference or analytical variance prediction.

    At fixed $\MA$, $\sigma_{s,{\rm mag}}$ increases monotonically with $\Msonic$, from $0.47$--$0.72$ at $\Msonic=0.5$ to $1.55$--$1.87$ at $\Msonic=10$. For $\Msonic\geq2$, it is smallest at $\MA=0.1$. The $\MA=0.5$ value is slightly smaller at $\Msonic=0.5$. The fitted widths generally exceed the relation of \citet{Molina2012}, especially at $\MA=0.1$, although it captures the qualitative broadening outside the strongest-field sequence. This difference is not a direct test of density variance because $\sigma_{s,i}$ can also compensate for a non-Gaussian $p_s$ \citep{Hopkins2013,SquireHopkins2017,MoczBurkhart2019,Beattie2022Intermittency} or $s$-dependent $(a_i,m_i)$.

\subsection{Magnitude PDFs of $|\grad \rho|$}\label{sec:magnitude_pdf_results}

    \autoref{fig:fp_gradrho_magnitude_atlas} compares the measured $p_y(y)$, where $y=\ln(L|\grad\rho|/\rho_0)$, with the isotropic Pearson prediction from the component posteriors (\autoref{sec:component_to_magnitude}). No parameters are fitted to the magnitude data, so this comparison tests the assumed joint distribution and directional averaging.

    Increasing $\Msonic$ shifts the $|\grad\rho|$ PDF toward larger gradients and broadens its support. The model locates the mode accurately in most $\MA\geq2$ panels and reproduces almost all of the PDF body over several decades in probability. Agreement is strongest near the mode and weaker in both tails. Indeed, the factor $e^{2y}$ in $\avg{(L|\grad\rho|/\rho_0)^2}=\int e^{2y}p_y(y)\,\mathrm{d}y$ gives increasing weight to the high-gradient tail.

    The residuals persist across adjacent bins. At $\MA=0.1$, especially for $\Msonic\leq4$, the prediction shifts toward larger 
    $\grad\rho$ and underpredicts the low-gradient tail. At high $\Msonic$, and in several more weakly magnetized panels, the predicted PDF also declines more slowly at large $\grad\rho$ than the measured PDF. These departures often exceed the propagated uncertainty of the component fits, indicating a systematic limitation of the isotropic joint model rather than fitting noise; nevertheless, the prediction reproduces the mode and the body of the PDF over several decades in probability without any fit to the magnitude data.

\subsection{Mach-number dependence of $\mathrm{Var}(|\grad\rho|)$}
\label{sec:raw_variance_mach}

    The measured $\mathrm{Var}(|\grad\rho|)$ increases by approximately four orders of magnitude between $\Msonic=0.5$ and $10$ (\autoref{fig:raw_variance_powerlaw}). At every $\Msonic$, the $\MA=0.1$ sequence has the smallest variance, while the other displayed $\MA$ remain more closely grouped. Compressibility, i.e., $\Msonic$, therefore dominates the variance (as in the standard $s$ PDF case), with $\MA$ changing mostly its normalization.

    Our model recovers the monotonic rise and the lower normalization for decreasing $\MA$. For $\Msonic < 1$ absolute relative errors are generally below a few tenths. But by $\Msonic=4$, several predictions differ by factors of two, and errors of that order remain at $\Msonic=10$ (shown in the inset panels of \autoref{fig:raw_variance_powerlaw}). Most likely the factors of two come from the fact that the underlying $s$ PDF is, itself, not Gaussian, and has increasing non-Gaussianity as $\Msonic$ increases \citep{Burkhart2009_density_stats,Federrath2009,Hopkins2013,SquireHopkins2017,Beattie2022Intermittency}. 
    
    Applying these PDFs to interstellar or laboratory plasmas requires assigning physical density and length scales to our simulations, as discussed in the following section.

    \begin{figure*}[t]
        \centering
        \includegraphics[width=\textwidth]{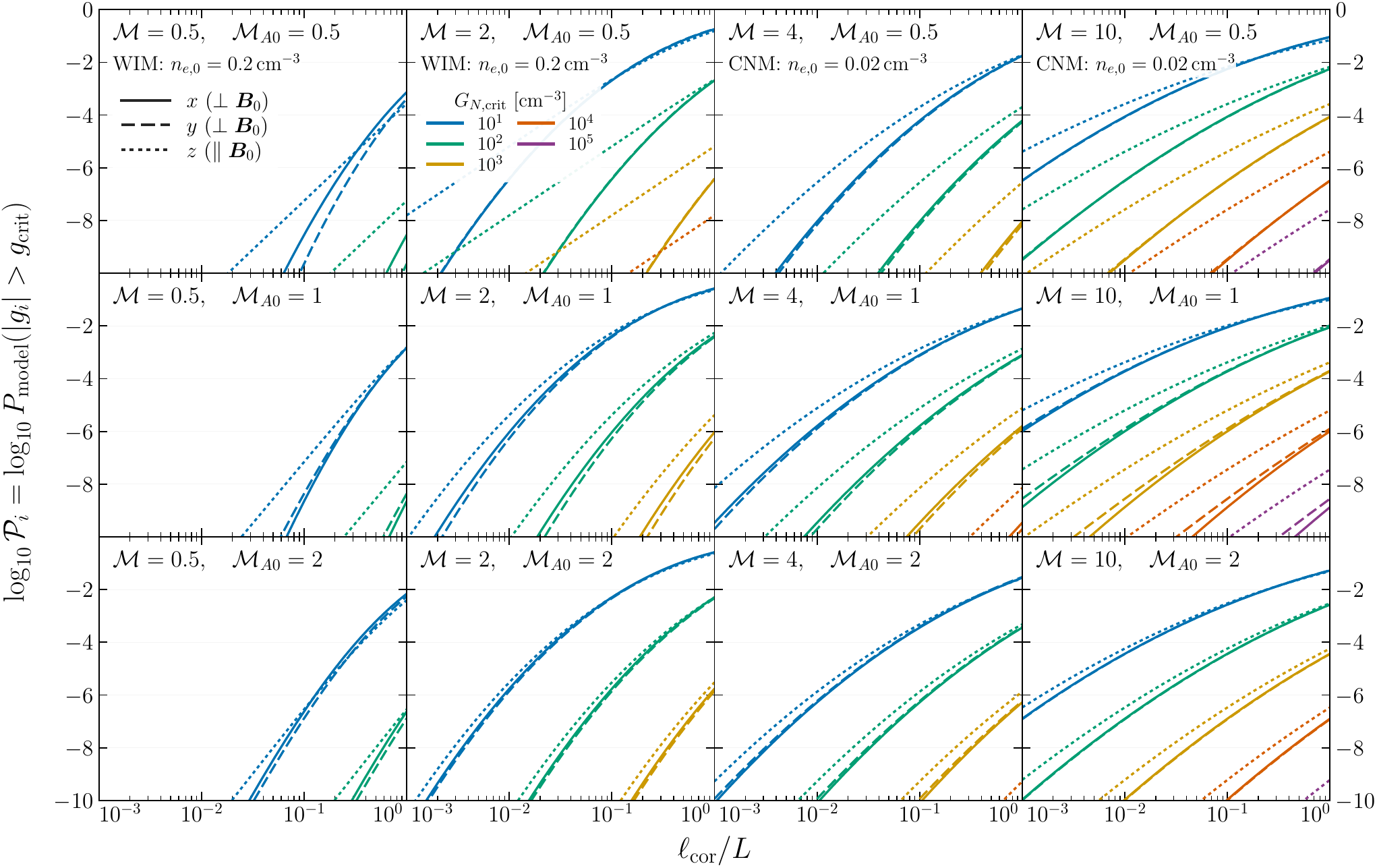}
        \caption{Single-lens exceedance probability $\mathcal P_i=P_{\mathrm{model}}(|g_i|>g_{\mathrm{crit}})$ as a function of the coherent lens depth relative to the turbulent-column depth, $\ell_{\mathrm{cor}}/L$ (\autoref{eq:ese_gradient_threshold}). We draw a representative gradient from the volume-weighted component PDF and assume it remains coherent through $\ell_{\mathrm{cor}}$. Columns show $\Msonic\in\{0.5,2,4,10\}$ and rows show $\MA\in\{0.5,1,2\}$. We adopt WIM conditions, $n_{e,0}=0.2\,\mathrm{cm}^{-3}$, for $\Msonic\in\{0.5,2\}$ and CNM conditions, $n_{e,0}=0.02\,\mathrm{cm}^{-3}$, for $\Msonic\in\{4,10\}$. Colors denote $G_{N,\mathrm{crit}}\in\{10^1,10^2,10^3,10^4,10^5\}\,\mathrm{cm}^{-3}$. Line styles distinguish the $x$, $y$, and $z$ components, with $\bm B_0\parallel\hat{\bm z}$ and each selected component lying in the sky plane. We evaluate the full analytical PDFs at the tabulated marginal posterior medians (\autoref{tab:fp_parameter_summary}). The curves show threshold choices, not posterior uncertainty. The figure omits $\mathcal P_i<10^{-10}$.}
        \label{fig:ese_ism_coherence}
    \end{figure*}
\section{Implications for interstellar gradients and laboratory diagnostics} \label{sec:applications}
\subsection{Interstellar column-gradient thresholds}\label{sec:ism_thresholds}
    In this section we use the component PDFs to estimate the probability of exceeding an electron-column-gradient threshold, assuming a prescribed coherence length through the line of sight. ESEs motivate representative thresholds $G_{N,\mathrm{crit}}=10^3$--$10^5\,\mathrm{cm}^{-3}$ \citep{Kempski2024ESE}, but we compute a sweep that extends more broadly to $10\,\mathrm{cm}^{-3}$, including more moderate gradients. Converting these column gradients into local electron densities depends on lens geometry \citep{CleggEtAl1998,SenkbeilEtAl2008ESE,BannisterEtAl2016ESE}. Highly elongated lenses can reduce the required local density contrast through line-of-sight alignment \citep{PenKing2012Convergent,Kempski2024ESE}. We therefore prescribe the coherent depth explicitly, without attempting to predict its distribution.
    
    We identify the turbulent-column depth $L$ with the physical length assigned to the simulation domain and prescribe a coherent path length $\ell_{\mathrm{cor}}\leq L$. We draw a representative gradient $g_i=L\partial_i\rho/\rho_0$ from the volume-weighted component PDF and assume that its amplitude and sign remain approximately constant through $\ell_{\mathrm{cor}}$. The components distinguish derivatives perpendicular ($i=x,y$) and parallel ($i=z$) to $\bm{B}_0$. Each calculation adopts a viewing direction for which the selected component lies in the sky plane.
    
    For fixed ionization, $n_e/n_{e,0}=\rho/\rho_0$, the coherent region contributes $\partial_iN_e\simeq n_{e,0}(\ell_{\mathrm{cor}}/L)g_i$. The corresponding model exceedance probability is
    \begin{equation}
        \mathcal P_i=P_{\mathrm{model}}\!\left(|g_i|>g_{\mathrm{crit}}\right),
        \qquad
        g_{\mathrm{crit}}=\frac{G_{N,\mathrm{crit}}/n_{e,0}}{\ell_{\mathrm{cor}}/L}.
        \label{eq:ese_gradient_threshold}
    \end{equation}
    At each prescribed $\ell_{\mathrm{cor}}/L$, we use the same fitted amplitude distribution. Thus $\mathcal P_i$ measures the fraction of volume-weighted gradient draws that exceed the threshold when extended coherently over that depth. Interpreting these samples as individual lenses is an additional assumption, but regardless the calculation still gives us some insight into how rare extreme gradients are.
    
    We consider $\MA\in\{0.5,1,2\}$ and adopt warm ionized medium (WIM) conditions, $n_{e,0}=0.2\,\mathrm{cm}^{-3}$, for $\Msonic\in\{0.5,2\}$, and cold neutral medium (CNM) conditions, $n_{e,0}=0.02\,\mathrm{cm}^{-3}$, for $\Msonic\in\{4,10\}$ \citep[Table~2]{Ferriere2020PlasmaTurbulence}. These phase assignments provide illustrative dimensionalizations of the simulations. For the CNM, we assume fixed ionization and ion--neutral coupling on the scales contributing to the gradients. At $G_{N,\mathrm{crit}}=10^4\,\mathrm{cm}^{-3}$, these choices give $g_{\mathrm{crit}}=5\times10^4L/\ell_{\mathrm{cor}}$ for the WIM and $5\times10^5L/\ell_{\mathrm{cor}}$ for the CNM.
    
    Integrating both tails of the component model gives
    \begin{align}
        \mathcal P_i
        &=\int_{-\infty}^{\infty}p_s(s)
        I_{\chi_i(s)}\!\left(m_i-\tfrac12,\tfrac12\right)\,\mathrm{d}s,
        \label{eq:ese_component_survival}\\
        \chi_i(s)&=\frac{(a_iL)^2e^{2s}}{(a_iL)^2e^{2s}+g_{\mathrm{crit}}^2},
    \end{align}
    where $I_x$ is the regularized incomplete beta function and $m_i>1/2$.\footnote{For the symmetric component PDF, $\mathcal P_i=2\int_{g_{\mathrm{crit}}}^{\infty}p_{g_i}(g)\,\mathrm{d}g$. Substituting the density mixture and evaluating the conditional Pearson tail gives $2\int_{g_{\mathrm{crit}}}^{\infty}p_{g_i}(g\mid s)\,\mathrm{d}g=I_{\chi_i(s)}(m_i-\tfrac12,\tfrac12)$.} We evaluate this expression at the marginal posterior medians of $(a_iL,m_i,\sigma_{s,i})$ in \autoref{tab:fp_parameter_summary}, with a Gaussian $p_s$ of mean $-\sigma_{s,i}^2/2$ and variance $\sigma_{s,i}^2$. These are point estimates obtained from the full normalized analytical PDF, including its extrapolated tails.
    
    \autoref{fig:ese_ism_coherence} shows how the competition between mean electron density, compressibility, and coherent depth determines the availability of gradients relevant to ESEs. The WIM has a tenfold larger adopted mean electron density than the CNM, reducing the dimensionless gradient required to reach a given column-gradient threshold. Strongly supersonic turbulence can nevertheless overcome this advantage by producing a much broader gradient distribution (e.g., as we show in \autoref{fig:raw_variance_powerlaw}, but for the volume $|\grad\rho|$). At $\ell_{\mathrm{cor}}/L=0.05$ and $G_{N,\mathrm{crit}}=10^4\,\mathrm{cm}^{-3}$, the maximum exceedance probability increases from $5.6\times10^{-12}$ for the $\Msonic=2$ WIM to $6.8\times10^{-9}$ for the $\Msonic=10$ CNM. The enhancement persists when comparing corresponding components at each sampled magnetization, $\MA\in\{0.5,1,2\}$. Thus the lower mean electron density of the CNM does not by itself make it an unfavorable environment for producing large refracting gradients.
    
    The distinction is between turbulent states as well as ISM phases. The subsonic WIM models strongly suppress ESE-scale gradients, while the mildly supersonic WIM produces a substantially larger population. Within the CNM, increasing $\Msonic$ from $4$ to $10$ likewise greatly increases the predicted abundance of extreme gradients. The $\Msonic=4$ CNM does not consistently exceed the $\Msonic=2$ WIM, demonstrating that a phase assignment alone does not determine the outcome. Within the adopted dimensionalizations, the most observably accessible gradients come from highly compressive turbulence, whose broad gradient distribution can compensate for a smaller electron fraction and mean electron density. Coherent depth provides a second route to large column gradients. Increasing $\ell_{\mathrm{cor}}$ allows a less extreme local gradient to reach the same observational threshold. For the $\Msonic=10$ CNM, extending the prescribed coherence to $\ell_{\mathrm{cor}}=L$ raises the maximum probabilities to $4.3\times10^{-4}$ and $6.5\times10^{-6}$ at thresholds of $10^3$ and $10^4\,\mathrm{cm}^{-3}$, respectively. Of course, these predictions use the analytical tails of the fitted PDFs, which are subject to the largest uncertainty, and converting the resulting gradient probabilities into an ESE occurrence rate additionally requires the abundance, viewing geometry, and transverse curvature of the coherent structures, which is beyond the scope of our study on the $\grad\rho$ statistics themselves.
        
\subsection{Shadowgraphy}
    \label{sec:lab_diagnostics}

    Shadowgraphy records spatial intensity variations produced by probe focusing and defocusing. For a thin plasma screen, uniform incident intensity $I_0$, and negligible diffraction and absorption, the deflection in \autoref{eq:intro_radio_deflection} gives the weak-focusing relation \citep{GopalEtAl2007Shadowgraphy,KasimEtAl2017Shadowgraphy}
    \begin{equation}
        \frac{\delta I}{I_0}
        \simeq-Z\grad_\perp\cdot\bm{\alpha}
        =\frac{Z}{2n_{\mathrm{cr},\lambda}}\nabla_\perp^2N_e,
        \qquad\left|Z\partial_j\alpha_i\right|\ll1,
        \label{eq:weak_shadowgraph_contrast}
    \end{equation}
    where $\delta I=I-I_0$, $Z$ is the screen-to-detector distance, and $i,j=x,y$. Thus, in this weak-contrast limit, shadowgraph contrast is proportional to the transverse Laplacian of the electron-column density, $\nabla_\perp^2 N_e$. In practice, this regime can be difficult to access because noise can overwhelm the small intensity variations.
    To properly reconstruct the electron density gradients from the measured intensity variations requires knowledge of the incident intensity and the boundary conditions, as well as a treatment of the mapping between screen and detector coordinates \citep{KasimEtAl2017Shadowgraphy,DaviesEtAl2023Shadowgraphy}. The one-point component PDF specifies the abundance of local refracting gradients. A spatial model consistent with these PDFs, including transverse structure and line-of-sight correlations, would allow synthetic shadowgraphs to test the optical signatures of the predicted non-Gaussian gradients.

\section{Summary and Conclusions}
\label{sec:conclusion}

    In this study we develop a three-parameter model for $\grad\rho$ statistics in driven, isothermal magnetohydrodynamic turbulence and test and calibrate it against 32 simulations spanning turbulent sonic Mach number, $0.5\leq\Msonic\leq10$ and mean-field Alfv\'enic Mach number, $0.1\leq\MA\leq10$ (\autoref{sec:methods}), relevant to a broad range of plasmas in the laboratory and in the plasma inside and outside of our Galaxy. Compression and velocity-gradient stretching in the exact evolution of $\grad \ln(\rho/\rho_0)$, allow us, under specific assumptions, to derive a stochastic differential equation (DE) with linear drift and quadratic diffusion for the fluctuations (\autoref{sec:gradient_evolution_model}). Via the Fokker--Planck equation for the stochastic DE, its stationary conditional PDFs are Pearson type VII, which we integrate over a Gaussian $p_s(s)$ to obtain $\grad\rho$ PDFs and moments (Sections~\ref{sec:stationary_component_pdf}--\ref{sec:moment_model}). We describe the key results in the following list.

\begin{enumerate}[label=\arabic*.,leftmargin=*]
    \item Independent fits of the three parameters ($a$, $m$, $\sigma_s$) reproduce the central peaks and the strong non-Gaussian wings of the signed component PDFs (\autoref{sec:component_pdf_results}, \autoref{fig:fp_drho_x_atlas}, and \autoref{fig:fp_drho_z_atlas}). Each of these parameters contributes to the variance of $\grad\rho$, and the compressibility, parameterized by $\Msonic$, produces the strongest parameter trend, e.g., the arithmetic component average $a_{\rm mag}$ (which increases the probability density of more extreme gradients) increases by factors of approximately $12$--$33$ between $\Msonic=0.5$ and $10$, whereas $m_{\rm mag}$ (which parameterizes the intermittent tails) shows no universal monotonic trend (\autoref{sec:fp_parameter_results}, \autoref{fig:fp_parameter_controls}, and \autoref{tab:fp_parameter_summary}). The strong non-Gaussian components of the PDF model and the data tell us that the $\grad\rho$ field is rich in intermittent structures.

    \item Both $\bm B$ and $\bm J$ preferentially lie tangent to density isosurfaces (\autoref{sec:morphology_alignment_results} and \autoref{fig:B_J_gradrho_alignment}). Together with the sheet-like organization of intense currents (e.g., current sheets), this geometry supports current-bearing density interfaces consistent with thermal--magnetic equilibrium (populations of local Harris sheets), that dominate the $\grad\rho$ statistics.

    \item Without fitting the magnitude data, the isotropic model constructed from the component fits (\autoref{sec:component_to_magnitude}) reproduces the mode and much of the log-magnitude PDF in most $\MA\geq2$ cases (\autoref{sec:magnitude_pdf_results} and \autoref{fig:fp_gradrho_magnitude_atlas}). Systematic discrepancies remain on both sides of the peak and in the tails, with the strongest departures at $\MA=0.1$. Accurate component PDFs therefore do not uniquely determine the magnitude distribution, which also depends on directional anisotropy and correlations between components.

    \item The measured $\mathrm{Var}(|\grad\rho|)$ increases by approximately four orders of magnitude between $\Msonic=0.5$ and $10$. The analytical prediction follows this rise and the reduced normalizations at lower $\MA$ (e.g., stronger magnetizations), but overpredicts supersonic values by factors of two in the displayed subset (\autoref{sec:raw_variance_mach} and \autoref{fig:raw_variance_powerlaw}). Most likely these factors could be reduced by including a more complex $s$ PDF, which includes non-Gaussianity in $s$.

    \item Applying the component PDFs to representative WIM and CNM conditions shows that strong compressibility can compensate for a low mean electron density when producing column gradients relevant to ESEs (\autoref{sec:ism_thresholds}). At $\ell_{\mathrm{cor}}/L=0.05$ and $G_{N,\mathrm{crit}}=10^4\,\mathrm{cm}^{-3}$, the maximum exceedance probability is approximately three orders of magnitude larger in the $\Msonic=10$ CNM than in the $\Msonic=2$ WIM, despite its tenfold lower mean electron density. Greater line-of-sight coherence further increases these probabilities. Within the adopted phase parameters, the models show that strongly supersonic turbulent sources (even with low $n_e$), and which produce vast amounts of current sheet structures \citep{Beattie2025Spectrum}, can create ESE-scale gradients (\autoref{fig:ese_ism_coherence}). Predicting ESE occurrence rates from our PDF model additionally requires the abundance, viewing geometry, and transverse column-density curvature of these structures.
    
    \item Combining our gradient statistics with transverse structure and line-of-sight correlations would enable synthetic shadowgraphs to test the optical signatures of non-Gaussian gradients.
\end{enumerate}

\begin{acknowledgments}
We thank Jack Hare for his thoughtful comments on the manuscript and useful discussions related to the relevance of this work for laboratory plasma experiments. \textbf{LLM usage disclosure.} OpenAI Codex and Anthropic Claude (Opus 4 and Fable 5 via Claude Code) were used to assist with language editing of the manuscript and with the development of data visualization code. All scientific content, methods, and conclusions were developed and verified by the authors, who take full responsibility for the final manuscript. J.~R.~B. acknowledges high-performance computing resources provided by the Leibniz Rechenzentrum and the Gauss Centre for Supercomputing through grants pr73fi, pn76gi, and pn76ga and GCS large-scale project 10391. J.~R.~B. also acknowledges support from NSF Award 2206756 and the Natural Sciences and Engineering Research Council of Canada (NSERC), funding reference number 568580. During preparation of this manuscript, J.~R.~B. was supported in part by NASA through NASA Hubble Fellowship grant HST-HF2-51597.001-A, awarded by the Space Telescope Science Institute and administered by AURA for NASA under contract NAS5-26555. This work is also supported by AFOSR under FA8655-23-1-7062, EPSRC and First Light Fusion under the AMPLIFI Prosperity Partnership, Sandia National Laboratories and the National Nuclear Security Administration (NNSA) under U.S. Department of Energy (DoE) DE-NA0004148. This work was performed under the auspices of the U.S. Department of Energy by Lawrence
Livermore National Laboratory under Contract DE-AC52-07NA27344. 
This report was prepared as an account of work sponsored by an agency of the United States Government. Neither the United States Government nor any agency thereof, nor any of their employees, makes any warranty, express or implied, or assumes any legal liability or responsibility for the accuracy, completeness, or usefulness of any information, apparatus, product, or process disclosed, or represents that its use would not infringe privately owned rights. Reference herein to any specific commercial product, process, or service by trade name, trademark, manufacturer, or otherwise does not necessarily constitute or imply its endorsement, recommendation, or favoring by the United States Government or any agency thereof. The views and opinions of authors expressed herein do not necessarily state or reflect those of the United States Government or any agency thereof.

\end{acknowledgments}
\clearpage
\onecolumngrid
\appendix

\section{Tabulated simulation and fit parameters}
\label{app:table}

\begingroup
\footnotesize
\setlength{\tabcolsep}{1.5pt}
\setlength{\LTcapwidth}{\textwidth}
\begin{longtable}{lccccccccc}
\caption{Measured simulation controls and fitted density-gradient PDF parameters.}\label{tab:fp_parameter_summary}\\
\toprule

\multicolumn{3}{c}{Simulation Parameters} &
\multicolumn{3}{c}{Component-Averaged Parameters} &
\multicolumn{4}{c}{Component Parameters}
\\
Simulation ID &
$\Msonic$ &
$\MA$ &
$a_{\rm mag}L$ &
$m_{\rm mag}$ &
$\sigma_{s,{\rm mag}}$ &
$i$ &
$a_iL$ &
$m_i$ &
$\sigma_{s,i}$
\\
(1) & (2) & (3) &
(4) & (5) & (6) &
(7) & (8) & (9) & (10)\\
\midrule
\endfirsthead
\multicolumn{10}{c}{TABLE \thetable{} (continued)}\\
\midrule

\multicolumn{3}{c}{Simulation Parameters} &
\multicolumn{3}{c}{Component-Averaged Parameters} &
\multicolumn{4}{c}{Component Parameters}
\\
Simulation ID &
$\Msonic$ &
$\MA$ &
$a_{\rm mag}L$ &
$m_{\rm mag}$ &
$\sigma_{s,{\rm mag}}$ &
$i$ &
$a_iL$ &
$m_i$ &
$\sigma_{s,i}$
\\
(1) & (2) & (3) &
(4) & (5) & (6) &
(7) & (8) & (9) & (10)\\
\midrule
\endhead
\midrule
\endfoot
M05MA01 & $0.578_{-0.074}^{+0.015}$ & $0.115_{-0.015}^{+0.0029}$ & $17_{-5.1}^{+11}$ & $9.88_{-4.5}^{+16}$ & $0.551_{-0.012}^{+0.01}$ & \raisebox{-0.5\height}{\shortstack[c]{\strut $x$ \\[2pt] \strut $y$ \\[2pt] \strut $z$}} & \raisebox{-0.5\height}{\shortstack[c]{\strut $24.6_{-8.2}^{+21}$ \\[2pt] \strut $21.1_{-7.2}^{+19}$ \\[2pt] \strut $0.623_{-0.0089}^{+0.01}$}} & \raisebox{-0.5\height}{\shortstack[c]{\strut $12.7_{-6.4}^{+29}$ \\[2pt] \strut $8.92_{-4.4}^{+20}$ \\[2pt] \strut $2.03_{-0.017}^{+0.017}$}} & \raisebox{-0.5\height}{\shortstack[c]{\strut $0.82_{-0.02}^{+0.017}$ \\[2pt] \strut $0.832_{-0.027}^{+0.021}$ \\[2pt] \strut $0.00157_{-0.0013}^{+0.0092}$}} \\[5pt]
M05MA05 & $0.540_{-0.038}^{+0.0050}$ & $0.540_{-0.038}^{+0.0050}$ & $18.4_{-4.7}^{+11}$ & $11.6_{-5.2}^{+22}$ & $0.473_{-0.01}^{+0.009}$ & \raisebox{-0.5\height}{\shortstack[c]{\strut $x$ \\[2pt] \strut $y$ \\[2pt] \strut $z$}} & \raisebox{-0.5\height}{\shortstack[c]{\strut $21.6_{-7}^{+18}$ \\[2pt] \strut $23.5_{-7.6}^{+20}$ \\[2pt] \strut $7.09_{-0.28}^{+0.078}$}} & \raisebox{-0.5\height}{\shortstack[c]{\strut $12.5_{-6.1}^{+26}$ \\[2pt] \strut $14.8_{-7.3}^{+33}$ \\[2pt] \strut $2.35_{-0.065}^{+0.027}$}} & \raisebox{-0.5\height}{\shortstack[c]{\strut $0.739_{-0.02}^{+0.016}$ \\[2pt] \strut $0.677_{-0.018}^{+0.016}$ \\[2pt] \strut $0.00197_{-0.0017}^{+0.014}$}} \\[5pt]
M05MA1 & $0.472_{-0.038}^{+0.015}$ & $0.944_{-0.077}^{+0.029}$ & $24.8_{-6}^{+12}$ & $10.3_{-4.2}^{+14}$ & $0.604_{-0.02}^{+0.02}$ & \raisebox{-0.5\height}{\shortstack[c]{\strut $x$ \\[2pt] \strut $y$ \\[2pt] \strut $z$}} & \raisebox{-0.5\height}{\shortstack[c]{\strut $31.3_{-10}^{+28}$ \\[2pt] \strut $24.5_{-7.9}^{+22}$ \\[2pt] \strut $12.6_{-1.8}^{+5.1}$}} & \raisebox{-0.5\height}{\shortstack[c]{\strut $13.1_{-6.4}^{+31}$ \\[2pt] \strut $8.95_{-4.2}^{+20}$ \\[2pt] \strut $3.23_{-0.55}^{+2}$}} & \raisebox{-0.5\height}{\shortstack[c]{\strut $0.643_{-0.021}^{+0.014}$ \\[2pt] \strut $0.645_{-0.032}^{+0.019}$ \\[2pt] \strut $0.542_{-0.044}^{+0.056}$}} \\[5pt]
M05MA2 & $0.454_{-0.035}^{+0.056}$ & $1.82_{-0.14}^{+0.22}$ & $28.9_{-7}^{+15}$ & $8.11_{-3.1}^{+11}$ & $0.685_{-0.026}^{+0.02}$ & \raisebox{-0.5\height}{\shortstack[c]{\strut $x$ \\[2pt] \strut $y$ \\[2pt] \strut $z$}} & \raisebox{-0.5\height}{\shortstack[c]{\strut $31.1_{-9.2}^{+28}$ \\[2pt] \strut $27.8_{-9.1}^{+25}$ \\[2pt] \strut $16.9_{-4.4}^{+14}$}} & \raisebox{-0.5\height}{\shortstack[c]{\strut $7.35_{-3.1}^{+16}$ \\[2pt] \strut $6.67_{-3}^{+14}$ \\[2pt] \strut $3.91_{-1.2}^{+6.6}$}} & \raisebox{-0.5\height}{\shortstack[c]{\strut $0.707_{-0.031}^{+0.021}$ \\[2pt] \strut $0.685_{-0.043}^{+0.025}$ \\[2pt] \strut $0.671_{-0.059}^{+0.047}$}} \\[5pt]
M05MA4 & $0.469_{-0.033}^{+0.062}$ & $3.75_{-0.27}^{+0.50}$ & $32.7_{-8.7}^{+19}$ & $9.78_{-4.2}^{+16}$ & $0.705_{-0.02}^{+0.015}$ & \raisebox{-0.5\height}{\shortstack[c]{\strut $x$ \\[2pt] \strut $y$ \\[2pt] \strut $z$}} & \raisebox{-0.5\height}{\shortstack[c]{\strut $32.4_{-10}^{+29}$ \\[2pt] \strut $29.5_{-9.9}^{+27}$ \\[2pt] \strut $24.1_{-6.4}^{+20}$}} & \raisebox{-0.5\height}{\shortstack[c]{\strut $8.34_{-3.8}^{+18}$ \\[2pt] \strut $7.63_{-3.6}^{+17}$ \\[2pt] \strut $5.27_{-1.9}^{+9.4}$}} & \raisebox{-0.5\height}{\shortstack[c]{\strut $0.725_{-0.031}^{+0.018}$ \\[2pt] \strut $0.7_{-0.036}^{+0.021}$ \\[2pt] \strut $0.703_{-0.038}^{+0.032}$}} \\[5pt]
M05MA6 & $0.489_{-0.023}^{+0.057}$ & $5.87_{-0.27}^{+0.68}$ & $30.5_{-8.4}^{+18}$ & $9.05_{-4}^{+15}$ & $0.697_{-0.026}^{+0.02}$ & \raisebox{-0.5\height}{\shortstack[c]{\strut $x$ \\[2pt] \strut $y$ \\[2pt] \strut $z$}} & \raisebox{-0.5\height}{\shortstack[c]{\strut $30.8_{-9.8}^{+28}$ \\[2pt] \strut $21.8_{-6.5}^{+21}$ \\[2pt] \strut $24.3_{-7}^{+20}$}} & \raisebox{-0.5\height}{\shortstack[c]{\strut $8.2_{-3.7}^{+19}$ \\[2pt] \strut $5.02_{-1.9}^{+10}$ \\[2pt] \strut $5.19_{-2}^{+9.2}$}} & \raisebox{-0.5\height}{\shortstack[c]{\strut $0.714_{-0.031}^{+0.019}$ \\[2pt] \strut $0.678_{-0.054}^{+0.036}$ \\[2pt] \strut $0.711_{-0.045}^{+0.031}$}} \\[5pt]
M05MA8 & $0.496_{-0.034}^{+0.063}$ & $7.94_{-0.54}^{+1.0}$ & $23.4_{-5.2}^{+11}$ & $6.24_{-2.2}^{+7}$ & $0.717_{-0.024}^{+0.019}$ & \raisebox{-0.5\height}{\shortstack[c]{\strut $x$ \\[2pt] \strut $y$ \\[2pt] \strut $z$}} & \raisebox{-0.5\height}{\shortstack[c]{\strut $25.7_{-8.1}^{+22}$ \\[2pt] \strut $17.7_{-3.6}^{+11}$ \\[2pt] \strut $19_{-3.9}^{+13}$}} & \raisebox{-0.5\height}{\shortstack[c]{\strut $6.62_{-2.9}^{+13}$ \\[2pt] \strut $3.84_{-0.98}^{+4.5}$ \\[2pt] \strut $4.13_{-1.1}^{+5.2}$}} & \raisebox{-0.5\height}{\shortstack[c]{\strut $0.74_{-0.041}^{+0.023}$ \\[2pt] \strut $0.72_{-0.041}^{+0.043}$ \\[2pt] \strut $0.7_{-0.041}^{+0.041}$}} \\[5pt]
M05MA10 & $0.496_{-0.023}^{+0.046}$ & $9.91_{-0.47}^{+0.92}$ & $22.1_{-5.2}^{+13}$ & $6.27_{-2.4}^{+9.9}$ & $0.68_{-0.028}^{+0.027}$ & \raisebox{-0.5\height}{\shortstack[c]{\strut $x$ \\[2pt] \strut $y$ \\[2pt] \strut $z$}} & \raisebox{-0.5\height}{\shortstack[c]{\strut $19_{-4.3}^{+15}$ \\[2pt] \strut $10.6_{-1.6}^{+3.7}$ \\[2pt] \strut $30.3_{-9.8}^{+26}$}} & \raisebox{-0.5\height}{\shortstack[c]{\strut $4.23_{-1.2}^{+6.9}$ \\[2pt] \strut $2.22_{-0.32}^{+0.88}$ \\[2pt] \strut $8.93_{-4.2}^{+19}$}} & \raisebox{-0.5\height}{\shortstack[c]{\strut $0.703_{-0.045}^{+0.042}$ \\[2pt] \strut $0.624_{-0.061}^{+0.073}$ \\[2pt] \strut $0.72_{-0.028}^{+0.017}$}} \\[5pt]
\midrule
M2MA01\textsuperscript{a} & $1.88_{-0.040}^{+0.059}$ & $0.0938_{-0.0020}^{+0.0029}$ & $127_{-38}^{+81}$ & $8.79_{-4}^{+15}$ & $0.881_{-0.012}^{+0.011}$ & \raisebox{-0.5\height}{\shortstack[c]{\strut $x$ \\[2pt] \strut $y$ \\[2pt] \strut $z$}} & \raisebox{-0.5\height}{\shortstack[c]{\strut $163_{-55}^{+1.4e+02}$ \\[2pt] \strut $173_{-58}^{+1.5e+02}$ \\[2pt] \strut $3.34_{-0.025}^{+0.032}$}} & \raisebox{-0.5\height}{\shortstack[c]{\strut $9.63_{-4.7}^{+21}$ \\[2pt] \strut $9.39_{-4.6}^{+21}$ \\[2pt] \strut $1.5_{-0.0028}^{+0.0063}$}} & \raisebox{-0.5\height}{\shortstack[c]{\strut $1.06_{-0.02}^{+0.017}$ \\[2pt] \strut $1.04_{-0.021}^{+0.018}$ \\[2pt] \strut $0.549_{-0.018}^{+0.016}$}} \\[5pt]
M2MA05 & $2.26_{-0.097}^{+0.081}$ & $0.565_{-0.024}^{+0.020}$ & $149_{-39}^{+91}$ & $9.73_{-4.2}^{+18}$ & $0.923_{-0.015}^{+0.015}$ & \raisebox{-0.5\height}{\shortstack[c]{\strut $x$ \\[2pt] \strut $y$ \\[2pt] \strut $z$}} & \raisebox{-0.5\height}{\shortstack[c]{\strut $186_{-63}^{+1.7e+02}$ \\[2pt] \strut $181_{-62}^{+1.6e+02}$ \\[2pt] \strut $41.7_{-2.7}^{+4}$}} & \raisebox{-0.5\height}{\shortstack[c]{\strut $11.2_{-5.6}^{+26}$ \\[2pt] \strut $10.4_{-5.2}^{+23}$ \\[2pt] \strut $1.82_{-0.093}^{+0.15}$}} & \raisebox{-0.5\height}{\shortstack[c]{\strut $0.978_{-0.02}^{+0.017}$ \\[2pt] \strut $0.971_{-0.02}^{+0.015}$ \\[2pt] \strut $0.821_{-0.032}^{+0.037}$}} \\[5pt]
M2MA1 & $2.01_{-0.13}^{+0.088}$ & $1.00_{-0.064}^{+0.044}$ & $303_{-89}^{+1.9e+02}$ & $18.3_{-9.3}^{+35}$ & $0.972_{-0.0099}^{+0.0082}$ & \raisebox{-0.5\height}{\shortstack[c]{\strut $x$ \\[2pt] \strut $y$ \\[2pt] \strut $z$}} & \raisebox{-0.5\height}{\shortstack[c]{\strut $257_{-83}^{+2.3e+02}$ \\[2pt] \strut $276_{-92}^{+2.5e+02}$ \\[2pt] \strut $230_{-79}^{+2.2e+02}$}} & \raisebox{-0.5\height}{\shortstack[c]{\strut $11.7_{-5.7}^{+27}$ \\[2pt] \strut $12.9_{-6.5}^{+31}$ \\[2pt] \strut $10.2_{-5.1}^{+25}$}} & \raisebox{-0.5\height}{\shortstack[c]{\strut $0.946_{-0.017}^{+0.014}$ \\[2pt] \strut $0.91_{-0.015}^{+0.011}$ \\[2pt] \strut $1.07_{-0.018}^{+0.013}$}} \\[5pt]
M2MA2 & $1.99_{-0.097}^{+0.13}$ & $1.99_{-0.097}^{+0.13}$ & $276_{-68}^{+1.7e+02}$ & $14.6_{-6.1}^{+28}$ & $0.994_{-0.0098}^{+0.0083}$ & \raisebox{-0.5\height}{\shortstack[c]{\strut $x$ \\[2pt] \strut $y$ \\[2pt] \strut $z$}} & \raisebox{-0.5\height}{\shortstack[c]{\strut $245_{-82}^{+2.2e+02}$ \\[2pt] \strut $248_{-80}^{+2.2e+02}$ \\[2pt] \strut $239_{-78}^{+2.1e+02}$}} & \raisebox{-0.5\height}{\shortstack[c]{\strut $10_{-4.9}^{+23}$ \\[2pt] \strut $10.7_{-5.1}^{+24}$ \\[2pt] \strut $11.1_{-5.4}^{+25}$}} & \raisebox{-0.5\height}{\shortstack[c]{\strut $0.975_{-0.02}^{+0.017}$ \\[2pt] \strut $0.967_{-0.017}^{+0.013}$ \\[2pt] \strut $1.04_{-0.015}^{+0.011}$}} \\[5pt]
M2MA4 & $2.03_{-0.074}^{+0.16}$ & $4.05_{-0.15}^{+0.32}$ & $235_{-62}^{+1.2e+02}$ & $10.5_{-4.5}^{+15}$ & $1.01_{-0.013}^{+0.011}$ & \raisebox{-0.5\height}{\shortstack[c]{\strut $x$ \\[2pt] \strut $y$ \\[2pt] \strut $z$}} & \raisebox{-0.5\height}{\shortstack[c]{\strut $224_{-74}^{+1.9e+02}$ \\[2pt] \strut $211_{-73}^{+2e+02}$ \\[2pt] \strut $208_{-70}^{+1.9e+02}$}} & \raisebox{-0.5\height}{\shortstack[c]{\strut $8.93_{-4.2}^{+19}$ \\[2pt] \strut $7.76_{-3.8}^{+18}$ \\[2pt] \strut $7.73_{-3.6}^{+17}$}} & \raisebox{-0.5\height}{\shortstack[c]{\strut $1.01_{-0.021}^{+0.015}$ \\[2pt] \strut $0.994_{-0.025}^{+0.016}$ \\[2pt] \strut $1.04_{-0.024}^{+0.017}$}} \\[5pt]
M2MA6 & $2.12_{-0.13}^{+0.13}$ & $6.35_{-0.39}^{+0.40}$ & $262_{-68}^{+1.4e+02}$ & $12.9_{-5.5}^{+20}$ & $1.02_{-0.011}^{+0.0093}$ & \raisebox{-0.5\height}{\shortstack[c]{\strut $x$ \\[2pt] \strut $y$ \\[2pt] \strut $z$}} & \raisebox{-0.5\height}{\shortstack[c]{\strut $230_{-74}^{+2e+02}$ \\[2pt] \strut $233_{-78}^{+2.1e+02}$ \\[2pt] \strut $226_{-75}^{+2e+02}$}} & \raisebox{-0.5\height}{\shortstack[c]{\strut $9.82_{-4.7}^{+21}$ \\[2pt] \strut $9.03_{-4.4}^{+20}$ \\[2pt] \strut $8.89_{-4.2}^{+20}$}} & \raisebox{-0.5\height}{\shortstack[c]{\strut $1_{-0.018}^{+0.013}$ \\[2pt] \strut $1.01_{-0.021}^{+0.015}$ \\[2pt] \strut $1.06_{-0.02}^{+0.015}$}} \\[5pt]
M2MA8 & $2.00_{-0.16}^{+0.14}$ & $8.00_{-0.65}^{+0.56}$ & $301_{-82}^{+2e+02}$ & $17.8_{-8.2}^{+38}$ & $0.939_{-0.0087}^{+0.0075}$ & \raisebox{-0.5\height}{\shortstack[c]{\strut $x$ \\[2pt] \strut $y$ \\[2pt] \strut $z$}} & \raisebox{-0.5\height}{\shortstack[c]{\strut $253_{-83}^{+2.2e+02}$ \\[2pt] \strut $249_{-80}^{+2.1e+02}$ \\[2pt] \strut $251_{-81}^{+2.2e+02}$}} & \raisebox{-0.5\height}{\shortstack[c]{\strut $11.5_{-5.6}^{+25}$ \\[2pt] \strut $11.3_{-5.4}^{+24}$ \\[2pt] \strut $11.5_{-5.6}^{+26}$}} & \raisebox{-0.5\height}{\shortstack[c]{\strut $0.934_{-0.016}^{+0.011}$ \\[2pt] \strut $0.935_{-0.017}^{+0.012}$ \\[2pt] \strut $0.951_{-0.016}^{+0.012}$}} \\[5pt]
M2MA10 & $2.07_{-0.21}^{+0.14}$ & $10.4_{-1.1}^{+0.72}$ & $219_{-62}^{+1.3e+02}$ & $11.3_{-5.3}^{+20}$ & $1.02_{-0.014}^{+0.012}$ & \raisebox{-0.5\height}{\shortstack[c]{\strut $x$ \\[2pt] \strut $y$ \\[2pt] \strut $z$}} & \raisebox{-0.5\height}{\shortstack[c]{\strut $188_{-64}^{+1.8e+02}$ \\[2pt] \strut $203_{-66}^{+1.8e+02}$ \\[2pt] \strut $169_{-58}^{+1.5e+02}$}} & \raisebox{-0.5\height}{\shortstack[c]{\strut $7.66_{-3.6}^{+18}$ \\[2pt] \strut $8.56_{-4}^{+19}$ \\[2pt] \strut $6.74_{-3.1}^{+14}$}} & \raisebox{-0.5\height}{\shortstack[c]{\strut $1.01_{-0.025}^{+0.015}$ \\[2pt] \strut $1.02_{-0.021}^{+0.016}$ \\[2pt] \strut $1.04_{-0.028}^{+0.019}$}} \\[5pt]
\midrule
M4MA01\textsuperscript{a} & $3.96_{-0.39}^{+0.072}$ & $0.0991_{-0.0098}^{+0.0018}$ & $224_{-66}^{+1.3e+02}$ & $8.05_{-3.5}^{+12}$ & $1.17_{-0.014}^{+0.019}$ & \raisebox{-0.5\height}{\shortstack[c]{\strut $x$ \\[2pt] \strut $y$ \\[2pt] \strut $z$}} & \raisebox{-0.5\height}{\shortstack[c]{\strut $285_{-98}^{+2.6e+02}$ \\[2pt] \strut $327_{-1.1e+02}^{+2.9e+02}$ \\[2pt] \strut $7.69_{-0.41}^{+1.1}$}} & \raisebox{-0.5\height}{\shortstack[c]{\strut $8.78_{-4.3}^{+20}$ \\[2pt] \strut $9.53_{-4.7}^{+21}$ \\[2pt] \strut $1.57_{-0.052}^{+0.15}$}} & \raisebox{-0.5\height}{\shortstack[c]{\strut $1.18_{-0.021}^{+0.017}$ \\[2pt] \strut $1.13_{-0.019}^{+0.02}$ \\[2pt] \strut $1.18_{-0.018}^{+0.037}$}} \\[5pt]
M4MA05 & $4.15_{-0.091}^{+0.10}$ & $0.519_{-0.011}^{+0.013}$ & $369_{-99}^{+1.9e+02}$ & $12.2_{-5.4}^{+18}$ & $1.25_{-0.013}^{+0.012}$ & \raisebox{-0.5\height}{\shortstack[c]{\strut $x$ \\[2pt] \strut $y$ \\[2pt] \strut $z$}} & \raisebox{-0.5\height}{\shortstack[c]{\strut $374_{-1.2e+02}^{+3.2e+02}$ \\[2pt] \strut $380_{-1.2e+02}^{+3.1e+02}$ \\[2pt] \strut $209_{-74}^{+1.7e+02}$}} & \raisebox{-0.5\height}{\shortstack[c]{\strut $10.7_{-5.2}^{+23}$ \\[2pt] \strut $10.9_{-5.3}^{+23}$ \\[2pt] \strut $4.75_{-2.1}^{+8.1}$}} & \raisebox{-0.5\height}{\shortstack[c]{\strut $1.18_{-0.015}^{+0.017}$ \\[2pt] \strut $1.17_{-0.016}^{+0.015}$ \\[2pt] \strut $1.41_{-0.033}^{+0.02}$}} \\[5pt]
M4MA1 & $4.08_{-0.24}^{+0.59}$ & $1.02_{-0.059}^{+0.15}$ & $466_{-1.3e+02}^{+2.7e+02}$ & $6.99_{-2.9}^{+11}$ & $1.46_{-0.018}^{+0.015}$ & \raisebox{-0.5\height}{\shortstack[c]{\strut $x$ \\[2pt] \strut $y$ \\[2pt] \strut $z$}} & \raisebox{-0.5\height}{\shortstack[c]{\strut $438_{-1.6e+02}^{+4e+02}$ \\[2pt] \strut $474_{-1.8e+02}^{+5.1e+02}$ \\[2pt] \strut $332_{-1.2e+02}^{+2.4e+02}$}} & \raisebox{-0.5\height}{\shortstack[c]{\strut $5.66_{-2.6}^{+12}$ \\[2pt] \strut $6.32_{-3.1}^{+17}$ \\[2pt] \strut $3.75_{-1.5}^{+5.1}$}} & \raisebox{-0.5\height}{\shortstack[c]{\strut $1.4_{-0.028}^{+0.021}$ \\[2pt] \strut $1.39_{-0.027}^{+0.021}$ \\[2pt] \strut $1.6_{-0.036}^{+0.026}$}} \\[5pt]
M4MA2 & $4.04_{-0.32}^{+0.18}$ & $2.02_{-0.16}^{+0.090}$ & $341_{-87}^{+1.7e+02}$ & $7.44_{-3}^{+9.4}$ & $1.44_{-0.015}^{+0.013}$ & \raisebox{-0.5\height}{\shortstack[c]{\strut $x$ \\[2pt] \strut $y$ \\[2pt] \strut $z$}} & \raisebox{-0.5\height}{\shortstack[c]{\strut $317_{-1.1e+02}^{+2.8e+02}$ \\[2pt] \strut $340_{-1.1e+02}^{+2.7e+02}$ \\[2pt] \strut $248_{-84}^{+1.9e+02}$}} & \raisebox{-0.5\height}{\shortstack[c]{\strut $6.02_{-2.8}^{+12}$ \\[2pt] \strut $6.19_{-2.7}^{+11}$ \\[2pt] \strut $4.49_{-1.9}^{+6.7}$}} & \raisebox{-0.5\height}{\shortstack[c]{\strut $1.41_{-0.025}^{+0.019}$ \\[2pt] \strut $1.39_{-0.022}^{+0.016}$ \\[2pt] \strut $1.53_{-0.03}^{+0.022}$}} \\[5pt]
M4MA4 & $3.96_{-0.18}^{+0.28}$ & $3.96_{-0.18}^{+0.28}$ & $337_{-94}^{+1.9e+02}$ & $8.39_{-3.7}^{+13}$ & $1.38_{-0.016}^{+0.013}$ & \raisebox{-0.5\height}{\shortstack[c]{\strut $x$ \\[2pt] \strut $y$ \\[2pt] \strut $z$}} & \raisebox{-0.5\height}{\shortstack[c]{\strut $292_{-1e+02}^{+2.5e+02}$ \\[2pt] \strut $310_{-1.1e+02}^{+2.8e+02}$ \\[2pt] \strut $266_{-94}^{+2.3e+02}$}} & \raisebox{-0.5\height}{\shortstack[c]{\strut $5.57_{-2.5}^{+11}$ \\[2pt] \strut $6.73_{-3.2}^{+15}$ \\[2pt] \strut $5.24_{-2.4}^{+10}$}} & \raisebox{-0.5\height}{\shortstack[c]{\strut $1.39_{-0.028}^{+0.021}$ \\[2pt] \strut $1.34_{-0.023}^{+0.024}$ \\[2pt] \strut $1.41_{-0.031}^{+0.023}$}} \\[5pt]
M4MA6 & $3.95_{-0.30}^{+0.17}$ & $5.93_{-0.45}^{+0.25}$ & $296_{-80}^{+1.6e+02}$ & $6.85_{-2.8}^{+9.9}$ & $1.38_{-0.017}^{+0.014}$ & \raisebox{-0.5\height}{\shortstack[c]{\strut $x$ \\[2pt] \strut $y$ \\[2pt] \strut $z$}} & \raisebox{-0.5\height}{\shortstack[c]{\strut $276_{-1e+02}^{+2.5e+02}$ \\[2pt] \strut $280_{-97}^{+2.5e+02}$ \\[2pt] \strut $246_{-89}^{+2.2e+02}$}} & \raisebox{-0.5\height}{\shortstack[c]{\strut $5.51_{-2.6}^{+11}$ \\[2pt] \strut $5.53_{-2.5}^{+11}$ \\[2pt] \strut $4.77_{-2.1}^{+9.4}$}} & \raisebox{-0.5\height}{\shortstack[c]{\strut $1.38_{-0.03}^{+0.02}$ \\[2pt] \strut $1.38_{-0.027}^{+0.02}$ \\[2pt] \strut $1.4_{-0.034}^{+0.022}$}} \\[5pt]
M4MA8 & $3.99_{-0.29}^{+0.041}$ & $7.98_{-0.58}^{+0.081}$ & $418_{-1.2e+02}^{+2.4e+02}$ & $6.24_{-2.6}^{+8.9}$ & $1.41_{-0.019}^{+0.016}$ & \raisebox{-0.5\height}{\shortstack[c]{\strut $x$ \\[2pt] \strut $y$ \\[2pt] \strut $z$}} & \raisebox{-0.5\height}{\shortstack[c]{\strut $365_{-1.3e+02}^{+3.1e+02}$ \\[2pt] \strut $371_{-1.4e+02}^{+3.4e+02}$ \\[2pt] \strut $374_{-1.3e+02}^{+3.4e+02}$}} & \raisebox{-0.5\height}{\shortstack[c]{\strut $4.57_{-2}^{+8}$ \\[2pt] \strut $4.64_{-2.1}^{+9.2}$ \\[2pt] \strut $4.65_{-2}^{+9}$}} & \raisebox{-0.5\height}{\shortstack[c]{\strut $1.41_{-0.034}^{+0.023}$ \\[2pt] \strut $1.41_{-0.034}^{+0.023}$ \\[2pt] \strut $1.43_{-0.033}^{+0.023}$}} \\[5pt]
M4MA10 & $3.93_{-0.30}^{+0.11}$ & $9.83_{-0.75}^{+0.29}$ & $280_{-74}^{+1.7e+02}$ & $6.44_{-2.6}^{+11}$ & $1.4_{-0.018}^{+0.014}$ & \raisebox{-0.5\height}{\shortstack[c]{\strut $x$ \\[2pt] \strut $y$ \\[2pt] \strut $z$}} & \raisebox{-0.5\height}{\shortstack[c]{\strut $257_{-92}^{+2.4e+02}$ \\[2pt] \strut $258_{-87}^{+1.9e+02}$ \\[2pt] \strut $249_{-91}^{+2.4e+02}$}} & \raisebox{-0.5\height}{\shortstack[c]{\strut $5.32_{-2.4}^{+11}$ \\[2pt] \strut $4.75_{-2}^{+6.9}$ \\[2pt] \strut $5.05_{-2.3}^{+11}$}} & \raisebox{-0.5\height}{\shortstack[c]{\strut $1.39_{-0.03}^{+0.02}$ \\[2pt] \strut $1.4_{-0.03}^{+0.02}$ \\[2pt] \strut $1.42_{-0.032}^{+0.022}$}} \\[5pt]
\midrule
M10MA01\textsuperscript{a} & $11.6_{-1.3}^{+0.23}$ & $0.116_{-0.013}^{+0.0023}$ & $309_{-93}^{+2.6e+02}$ & $7.14_{-3.1}^{+17}$ & $1.55_{-0.016}^{+0.017}$ & \raisebox{-0.5\height}{\shortstack[c]{\strut $x$ \\[2pt] \strut $y$ \\[2pt] \strut $z$}} & \raisebox{-0.5\height}{\shortstack[c]{\strut $407_{-1.6e+02}^{+4.5e+02}$ \\[2pt] \strut $388_{-1.3e+02}^{+3e+02}$ \\[2pt] \strut $36.5_{-4.5}^{+17}$}} & \raisebox{-0.5\height}{\shortstack[c]{\strut $7.76_{-4.1}^{+22}$ \\[2pt] \strut $7.22_{-3.3}^{+13}$ \\[2pt] \strut $1.66_{-0.13}^{+0.61}$}} & \raisebox{-0.5\height}{\shortstack[c]{\strut $1.38_{-0.024}^{+0.015}$ \\[2pt] \strut $1.3_{-0.02}^{+0.014}$ \\[2pt] \strut $1.98_{-0.03}^{+0.045}$}} \\[5pt]
M10MA05\textsuperscript{a} & $10.7_{-0.54}^{+0.77}$ & $0.534_{-0.027}^{+0.038}$ & $601_{-1.8e+02}^{+3e+02}$ & $3.62_{-1.3}^{+3.8}$ & $1.85_{-0.024}^{+0.022}$ & \raisebox{-0.5\height}{\shortstack[c]{\strut $x$ \\[2pt] \strut $y$ \\[2pt] \strut $z$}} & \raisebox{-0.5\height}{\shortstack[c]{\strut $606_{-2.3e+02}^{+4.9e+02}$ \\[2pt] \strut $618_{-2.4e+02}^{+5.6e+02}$ \\[2pt] \strut $349_{-82}^{+2.3e+02}$}} & \raisebox{-0.5\height}{\shortstack[c]{\strut $3.26_{-1.3}^{+4.7}$ \\[2pt] \strut $3.37_{-1.4}^{+5.7}$ \\[2pt] \strut $1.9_{-0.33}^{+1.3}$}} & \raisebox{-0.5\height}{\shortstack[c]{\strut $1.73_{-0.045}^{+0.029}$ \\[2pt] \strut $1.71_{-0.045}^{+0.029}$ \\[2pt] \strut $2.12_{-0.042}^{+0.044}$}} \\[5pt]
M10MA1 & $10.0_{-0.90}^{+0.81}$ & $1.00_{-0.090}^{+0.081}$ & $792_{-2.2e+02}^{+4.1e+02}$ & $3.36_{-1.1}^{+3.7}$ & $1.87_{-0.024}^{+0.021}$ & \raisebox{-0.5\height}{\shortstack[c]{\strut $x$ \\[2pt] \strut $y$ \\[2pt] \strut $z$}} & \raisebox{-0.5\height}{\shortstack[c]{\strut $701_{-2.6e+02}^{+6.6e+02}$ \\[2pt] \strut $768_{-3.1e+02}^{+7.3e+02}$ \\[2pt] \strut $556_{-1.5e+02}^{+4.6e+02}$}} & \raisebox{-0.5\height}{\shortstack[c]{\strut $2.73_{-0.98}^{+4.2}$ \\[2pt] \strut $3.02_{-1.2}^{+5.1}$ \\[2pt] \strut $2.04_{-0.44}^{+2}$}} & \raisebox{-0.5\height}{\shortstack[c]{\strut $1.78_{-0.052}^{+0.033}$ \\[2pt] \strut $1.78_{-0.05}^{+0.03}$ \\[2pt] \strut $2.05_{-0.043}^{+0.042}$}} \\[5pt]
M10MA2 & $10.0_{-0.68}^{+0.62}$ & $2.01_{-0.14}^{+0.12}$ & $411_{-1.3e+02}^{+2.6e+02}$ & $4.39_{-1.9}^{+6.7}$ & $1.83_{-0.024}^{+0.022}$ & \raisebox{-0.5\height}{\shortstack[c]{\strut $x$ \\[2pt] \strut $y$ \\[2pt] \strut $z$}} & \raisebox{-0.5\height}{\shortstack[c]{\strut $347_{-1.4e+02}^{+3.3e+02}$ \\[2pt] \strut $330_{-1.3e+02}^{+3.5e+02}$ \\[2pt] \strut $301_{-1.2e+02}^{+2.8e+02}$}} & \raisebox{-0.5\height}{\shortstack[c]{\strut $3.12_{-1.3}^{+5.4}$ \\[2pt] \strut $2.91_{-1.1}^{+5.4}$ \\[2pt] \strut $2.71_{-0.98}^{+4.2}$}} & \raisebox{-0.5\height}{\shortstack[c]{\strut $1.81_{-0.05}^{+0.032}$ \\[2pt] \strut $1.78_{-0.055}^{+0.034}$ \\[2pt] \strut $1.92_{-0.05}^{+0.035}$}} \\[5pt]
M10MA4 & $10.4_{-0.99}^{+0.29}$ & $4.16_{-0.40}^{+0.12}$ & $398_{-1.2e+02}^{+2.4e+02}$ & $4.27_{-1.7}^{+5.9}$ & $1.79_{-0.024}^{+0.021}$ & \raisebox{-0.5\height}{\shortstack[c]{\strut $x$ \\[2pt] \strut $y$ \\[2pt] \strut $z$}} & \raisebox{-0.5\height}{\shortstack[c]{\strut $329_{-1.3e+02}^{+3.4e+02}$ \\[2pt] \strut $315_{-1.2e+02}^{+3.1e+02}$ \\[2pt] \strut $343_{-1.4e+02}^{+3.3e+02}$}} & \raisebox{-0.5\height}{\shortstack[c]{\strut $3_{-1.2}^{+5.6}$ \\[2pt] \strut $2.85_{-1.1}^{+4.9}$ \\[2pt] \strut $3.14_{-1.3}^{+5.5}$}} & \raisebox{-0.5\height}{\shortstack[c]{\strut $1.79_{-0.053}^{+0.033}$ \\[2pt] \strut $1.76_{-0.053}^{+0.034}$ \\[2pt] \strut $1.82_{-0.048}^{+0.032}$}} \\[5pt]
M10MA6 & $9.35_{-0.92}^{+0.78}$ & $5.61_{-0.55}^{+0.47}$ & $395_{-1.2e+02}^{+2.3e+02}$ & $4.41_{-1.8}^{+6}$ & $1.76_{-0.024}^{+0.02}$ & \raisebox{-0.5\height}{\shortstack[c]{\strut $x$ \\[2pt] \strut $y$ \\[2pt] \strut $z$}} & \raisebox{-0.5\height}{\shortstack[c]{\strut $333_{-1.4e+02}^{+3.5e+02}$ \\[2pt] \strut $337_{-1.3e+02}^{+3.2e+02}$ \\[2pt] \strut $316_{-1.3e+02}^{+3.4e+02}$}} & \raisebox{-0.5\height}{\shortstack[c]{\strut $3.1_{-1.3}^{+6}$ \\[2pt] \strut $3.24_{-1.3}^{+5.7}$ \\[2pt] \strut $3.04_{-1.2}^{+6}$}} & \raisebox{-0.5\height}{\shortstack[c]{\strut $1.79_{-0.051}^{+0.032}$ \\[2pt] \strut $1.73_{-0.05}^{+0.027}$ \\[2pt] \strut $1.79_{-0.052}^{+0.033}$}} \\[5pt]
M10MA8 & $9.73_{-0.71}^{+0.47}$ & $7.78_{-0.56}^{+0.38}$ & $756_{-2.3e+02}^{+4.2e+02}$ & $4.01_{-1.6}^{+4.6}$ & $1.73_{-0.026}^{+0.023}$ & \raisebox{-0.5\height}{\shortstack[c]{\strut $x$ \\[2pt] \strut $y$ \\[2pt] \strut $z$}} & \raisebox{-0.5\height}{\shortstack[c]{\strut $630_{-2.5e+02}^{+7e+02}$ \\[2pt] \strut $612_{-2.4e+02}^{+6.6e+02}$ \\[2pt] \strut $636_{-2.5e+02}^{+6.8e+02}$}} & \raisebox{-0.5\height}{\shortstack[c]{\strut $2.87_{-1.1}^{+5.7}$ \\[2pt] \strut $2.74_{-1}^{+5.1}$ \\[2pt] \strut $2.89_{-1.1}^{+5.5}$}} & \raisebox{-0.5\height}{\shortstack[c]{\strut $1.72_{-0.055}^{+0.036}$ \\[2pt] \strut $1.74_{-0.056}^{+0.037}$ \\[2pt] \strut $1.74_{-0.055}^{+0.035}$}} \\[5pt]
M10MA10 & $9.65_{-0.91}^{+0.37}$ & $9.65_{-0.91}^{+0.37}$ & $389_{-1.2e+02}^{+2.8e+02}$ & $4.83_{-2}^{+9.2}$ & $1.74_{-0.024}^{+0.023}$ & \raisebox{-0.5\height}{\shortstack[c]{\strut $x$ \\[2pt] \strut $y$ \\[2pt] \strut $z$}} & \raisebox{-0.5\height}{\shortstack[c]{\strut $336_{-1.4e+02}^{+3.6e+02}$ \\[2pt] \strut $293_{-1.2e+02}^{+3e+02}$ \\[2pt] \strut $313_{-1.3e+02}^{+3.4e+02}$}} & \raisebox{-0.5\height}{\shortstack[c]{\strut $3.52_{-1.5}^{+7.6}$ \\[2pt] \strut $2.84_{-1.1}^{+5.1}$ \\[2pt] \strut $3.32_{-1.4}^{+6.9}$}} & \raisebox{-0.5\height}{\shortstack[c]{\strut $1.74_{-0.048}^{+0.029}$ \\[2pt] \strut $1.75_{-0.055}^{+0.035}$ \\[2pt] \strut $1.74_{-0.051}^{+0.03}$}} \\[5pt]
\end{longtable}
\noindent Each simulation has three component entries, $i=x,y,z$, listed in column (7). Columns (1)--(3) give the simulation identifier and temporal medians of the volume-weighted rms sonic and mean-field Alfv\'enic Mach numbers over $5\leq t/t_0\leq10$. The quoted uncertainties give the distances to the 16th and 84th temporal percentiles. Columns (4)--(6) give the arithmetic component averages defined in \autoref{eq:component_parameter_average}, obtained by independently resampling the three component posteriors and averaging each draw. These are neither parameters fitted to the magnitude PDF nor mapped radial parameters. Their intervals propagate within-component posterior uncertainty without separately including between-direction scatter. Columns (8)--(10) give posterior medians and central 68\% credible intervals for independent component fits in $(a_i,m_i,\sigma_{s,i})$. The simulation controls and component averages apply to all three entries. All gradient scales are dimensionless, $aL$.

\noindent\textsuperscript{a}At least one component posterior assigns $\geq10\%$ probability to $3/2<m_i<3/2+0.05$, immediately above the finite-variance boundary. This flag identifies sensitivity in an individual component fit, not necessarily in the component average $m_{\rm mag}$.
\endgroup

\onecolumngrid

\section{Coarse-graining the gradient evolution}
\label{app:fp_coarse_graining}

\subsection{Conditional increments}
\label{app:fp_increments}

Time-resolved increments along fluid trajectories can constrain the drift and diffusion coefficients introduced in \autoref{sec:gradient_evolution_model}. Integrating the exact gradient tendency in \autoref{eq:fp_grad_s_evolution} gives
\begin{equation}
    \Delta(\partial_i s)
    =
    \int_t^{t+\Delta t}R_i(t')\,\mathrm{d}t' .
\end{equation}
The increments follow fluid trajectories, not fixed grid cells. The coarse-graining interval must satisfy $\tau_R\ll\Delta t\ll\tau_{\rm resolved}$, with $s$ remaining within its conditioning bin. We do not evaluate these increments or test the scale separation and finite-lag corrections here \citep{CallahamEtAl2021Langevin}.

Conditioning on the initial $\partial_i s$ and $s$, we separate each increment into its conditional mean and a zero-mean residual,
\begin{equation}
    \Delta(\partial_i s)
    =
    A_i(\partial_i s,s)\Delta t+\delta I_i,
    \qquad
    \avg{\delta I_i\mid \partial_i s,\,s}=0,
    \label{eq:app_fp_increment_split}
\end{equation}
where
\begin{equation}
    A_i(\partial_i s,s)
    \equiv
    \frac{\avg{\Delta(\partial_i s)\mid \partial_i s,\,s}}{\Delta t}
    .
    \label{eq:app_fp_conditional_drift}
\end{equation}
We assume reflection symmetry of the coarse-grained transition law, $p[\Delta(\partial_i s)\mid\partial_i s,s]=p[-\Delta(\partial_i s)\mid-\partial_i s,s]$. The conditional drift is then odd in $\partial_i s$, while the conditional variance is even. Retaining the leading terms gives
\begin{equation}
    A_i(\partial_i s,s)
    \simeq
    -\gamma_i(s)\partial_i s,
\end{equation}
and we approximate the conditional diffusion coefficient as
\begin{equation}
    B_i(\partial_i s,s)
    \equiv
    \frac{\avg{\delta I_i^2\mid \partial_i s,\,s}}{2\Delta t}
    \simeq
    \kappa_{0,i}(s)+\kappa_{1,i}(s)(\partial_i s)^2.
    \label{eq:app_fp_quadratic_scatter_model}
\end{equation}
Matching the first two conditional increment moments to $\delta I_i=\sqrt{2B_i}\,\Delta W_i$, with $\avg{\Delta W_i^2}=\Delta t$, motivates the effective It\^o model. For smooth $R_i$, $\Delta(\partial_i s)=R_i\Delta t+O(\Delta t^2)$, so $B_i$ vanishes as $\Delta t\rightarrow0$. Nonzero effective diffusion therefore requires finite coarse-graining, not an exact stochastic representation of the deterministic dynamics. Substituting the integrated tendency into the definition of $B_i$ in \autoref{eq:app_fp_quadratic_scatter_model} gives the exact two-time covariance expression
\begin{equation}
    B_i(\partial_i s,s)
    =\frac{1}{2\Delta t}
    \int_t^{t+\Delta t}\!\mathrm{d}t'
    \int_t^{t+\Delta t}\!\mathrm{d}t''\,
    \operatorname{Cov}\!\left[
        R_i(t'),R_i(t'')
        \mid\partial_i s(t),s(t)
    \right].
    \label{eq:app_fp_B_two_time}
\end{equation}
Under local stationarity and scale separation, this expression reduces approximately to the residual variance multiplied by its integrated autocorrelation time:
\begin{equation}
    B_i(\partial_i s,s)
    \simeq
    \tau_{R_i}(\partial_i s,s)
    \avg{
    \left[
        R_i-\avg{R_i\mid \partial_i s,\,s}
    \right]^2
    \mid \partial_i s,\,s},
    \label{eq:app_fp_B_correlation_time}
\end{equation}
where $\tau_{R_i}$ is the integrated autocorrelation time of the total residual tendency in the same conditional bin. It requires independent measurement or calibration and cannot be inferred from a single snapshot. The instantaneous variance expands exactly as
\begin{align}
    \operatorname{Var}(R_i\mid\partial_i s,s)
    &=\operatorname{Var}\!\left[
        \partial_i\theta+\sum_{j\ne i}(\partial_i u_j)(\partial_j s)
        \mid\partial_i s,s
    \right]
    +(\partial_i s)^2
    \operatorname{Var}(\partial_i u_i\mid\partial_i s,s)
    \nonumber\\
    &\quad+2(\partial_i s)\,
    \operatorname{Cov}\!\left[
        \partial_i\theta+\sum_{j\ne i}(\partial_i u_j)(\partial_j s),
        \partial_i u_i
        \mid\partial_i s,s
    \right].
    \label{eq:app_fp_tendency_covariance}
\end{align}
Equations~\eqref{eq:app_fp_B_correlation_time} and~\eqref{eq:app_fp_tendency_covariance} give constant-plus-quadratic diffusion if the two variance--correlation-time products are approximately independent of $\partial_i s$ and the covariance term is negligible. These are sufficient assumptions, not consequences of the exact dynamics. Reflection symmetry also permits an odd conditional covariance, whose leading term modifies the coefficient of $(\partial_i s)^2$. Further state dependence can generate higher even powers. The single $\tau_{R_i}$ characterizes the total residual, not separate compression and deformation contributions.

Conditioning increments on their initial state specifies the It\^o convention. Converting the same noise amplitude from Stratonovich to It\^o adds $\tfrac14\partial_{(\partial_i s)}[2\kappa_{0,i}+2\kappa_{1,i}(\partial_i s)^2]=\kappa_{1,i}\partial_i s$ to the drift at fixed $s$ \citep[see][Eqs.~11--12]{Monthus2023Pearson}. The effective drift $-\gamma_i\partial_i s$ already includes this correction, which must not be added again to \autoref{eq:fp_component_sde}.

\subsection{Component rate estimates}
\label{app:fp_component_rates}

Within each $s$ bin, a zero-intercept least-squares fit of the coarse-grained drift $A_i$, rather than the instantaneous tendency $R_i$, to $-\gamma_i\partial_i s$ gives
\begin{equation}
    \gamma_i(s)
    =
    -
    \frac{\avg{(\partial_i s)A_i(\partial_i s,s)\mid s}}
    {\avg{(\partial_i s)^2\mid s}} .
    \label{eq:fp_gamma_budget}
\end{equation}
An unconstrained least-squares fit of $B_i$ to $\kappa_{0,i}+\kappa_{1,i}(\partial_i s)^2$ gives
\begin{align}
    \kappa_{1,i}(s)
    &=
    \frac{
    \avg{(\partial_i s)^2B_i(\partial_i s,s)\mid s}
    -
    \avg{(\partial_i s)^2\mid s}
    \avg{B_i(\partial_i s,s)\mid s}
    }
    {
    \avg{(\partial_i s)^4\mid s}
    -
    \avg{(\partial_i s)^2\mid s}^2
    },
    \nonumber\\
    \kappa_{0,i}(s)
    &=
    \avg{B_i(\partial_i s,s)\mid s}
    -
    \kappa_{1,i}(s)\avg{(\partial_i s)^2\mid s}.
    \label{eq:fp_kappa_budget}
\end{align}
The drift fit requires a finite, nonzero second moment. The diffusion fit requires a finite fourth moment ($m_i>5/2$ for the untruncated Pearson law), $\operatorname{Var}[(\partial_i s)^2\mid s]>0$, and coefficients satisfying $\kappa_{0,i}>0$ and $\kappa_{1,i}\geq0$. We do not evaluate these estimators, so their moment requirements do not restrict the stationary PDF fits.

For $\kappa_{1,i}>0$, \autoref{eq:fp_pearson_params} maps these rates to $a_i(s)$ and $m_i(s)$, allowing comparison with stationary conditional-PDF fits under the conditions in \autoref{app:fp_increments}. Parameters fitted after density marginalization need not equal averages of these conditional estimates. The rates do not determine $p_s(s)$ or $\sigma_s$.

\clearpage
\section{Supplementary figures}
\label{app:extrafigs}

\begin{figure}[!ht]
    \centering
    \includegraphics[width=0.94\linewidth,height=0.82\textheight,keepaspectratio]{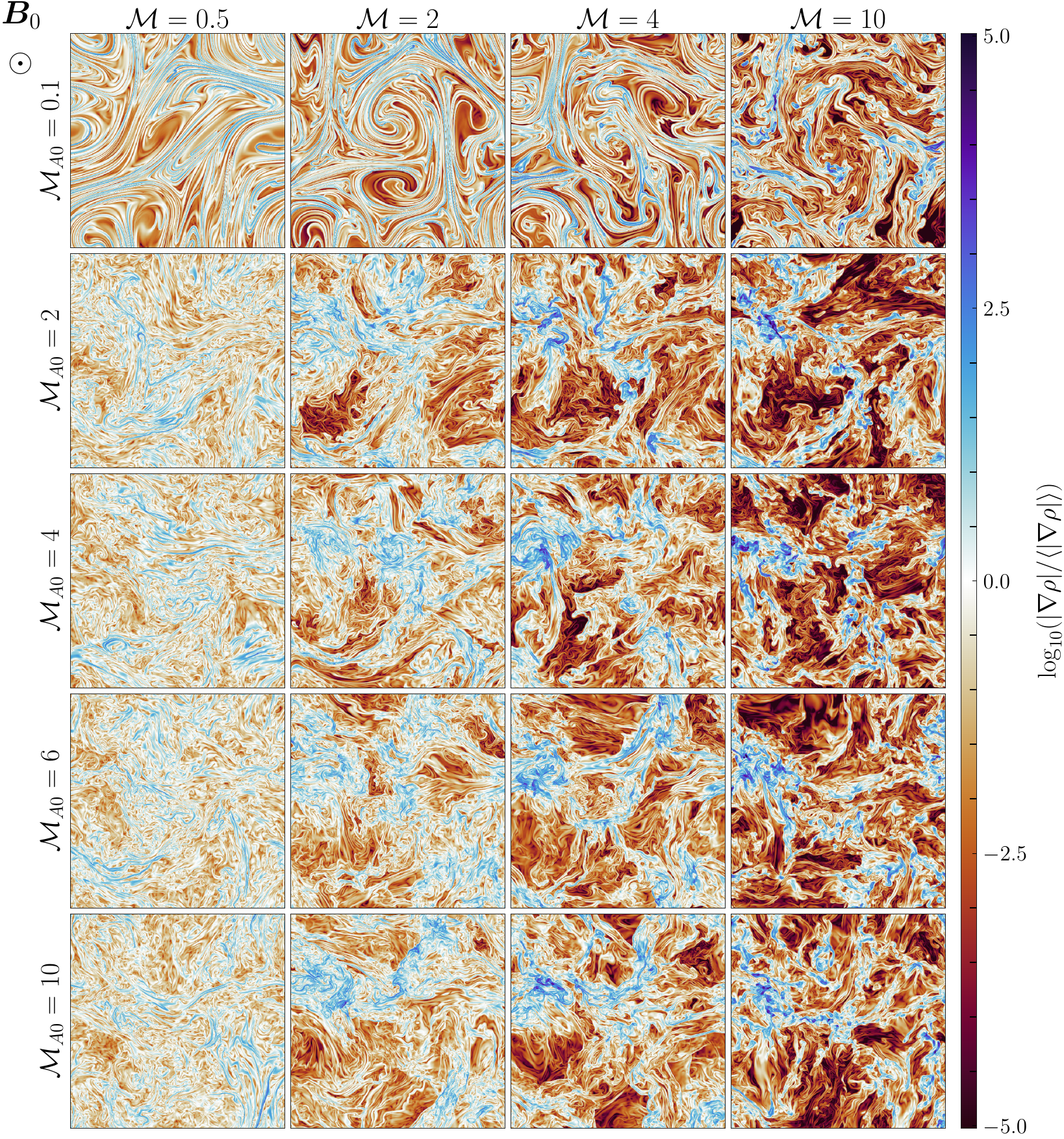}
    \caption{Maps show $x$--$y$ slices through the $z$ midplane, with the same snapshot, normalization, and Mach-number layout as \autoref{fig:grad_midplanes_sidebyside}. The guide field $\bm{B}_0=B_0\hat{\bm{z}}$ is perpendicular to the image plane.\label{fig:fulldensgradmidplane=z}}
\end{figure}

\begin{figure}[p]
    \centering
    \includegraphics[width=\linewidth]{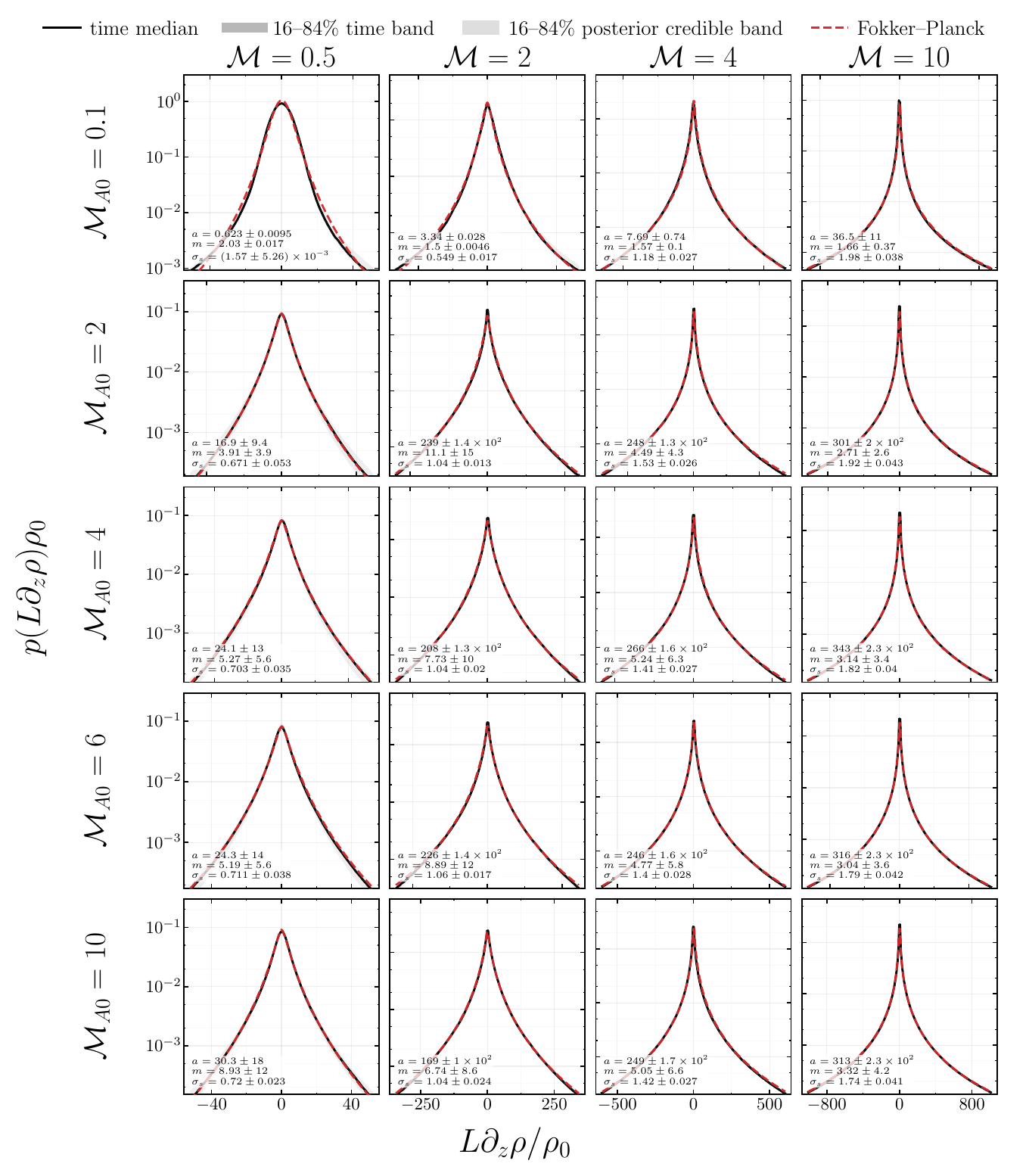}
    \caption{PDFs of the guide-field-parallel component $g_z=L\partial_z\rho/\rho_0$, with the layout, normalization, and uncertainty conventions of \autoref{fig:fp_drho_x_atlas}. At $\mathcal{M}_{A0}=0.1$, the posterior-median scales satisfy $\widetilde a_x/\widetilde a_z\simeq(39,49,37,11)$ for $\mathcal{M}=(0.5,2,4,10)$. Directional differences in the PDFs and fitted parameters weaken for $\mathcal{M}_{A0}\geq2$, as discussed in \autoref{sec:component_pdf_results}.\label{fig:fp_drho_z_atlas}}
\end{figure}


\clearpage
\twocolumngrid
\bibliographystyle{apsrev4-2}
\bibliography{refs}

\end{document}